\documentclass[trackchanges]{aastex701}
\usepackage{multirow}
\usepackage{makecell}
\usepackage{hyperref}
\usepackage{booktabs}
\usepackage{amssymb}
\usepackage{threeparttable}

\usepackage{amsmath}

\begin{document}

\title{A Physics-guided
Deep Learning Approach to 
Reconstructing
Photospheric Vector Magnetograms of Solar Active Regions
for SOHO/MDI
with Uncertainty 
Estimation}

\shorttitle{Reconstructing
Photospheric Vector Magnetograms of Solar ARs}
\shortauthors{Xu et al.}

\author[orcid=0009-0008-1653-9357, gname='Chunhui', sname='Xu']{Chunhui Xu}
\affiliation{Institute for Space Weather Sciences, New Jersey Institute of Technology, University Heights, Newark, NJ 07102, USA}
\affiliation{Department of Computer Science, New Jersey Institute of Technology, University Heights, Newark, NJ 07102, USA}
\email{cx4@njit.edu}

\author[orcid=0000-0001-9181-5325, gname='Yan', sname='Xu']{Yan Xu}
\affiliation{Institute for Space Weather Sciences, New Jersey Institute of Technology, University Heights, Newark, NJ 07102, USA}
\affiliation{Department of Physics, New Jersey Institute of Technology, University Heights, Newark, NJ 07102, USA}
\email{yan.xu@njit.edu}

\correspondingauthor{Jason Wang, Haimin Wang}
\email{wangj@njit.edu, haimin.wang@njit.edu}  

\author[orcid=0000-0002-2486-1097, gname='Jason T. L.', sname='Wang']{Jason T. L. Wang}
\affiliation{Institute for Space Weather Sciences, New Jersey Institute of Technology, University Heights, Newark, NJ 07102, USA}
\affiliation{Department of Computer Science, New Jersey Institute of Technology, University Heights, Newark, NJ 07102, USA}
\email{wangj@njit.edu}

\author[orcid=0000-0002-5233-565X, gname='Haimin', sname='Wang']{Haimin Wang}
\affiliation{Institute for Space Weather Sciences, New Jersey Institute of Technology, University Heights, Newark, NJ 07102, USA}
\affiliation{Department of Physics, New Jersey Institute of Technology, University Heights, Newark, NJ 07102, USA}
\affiliation{Big Bear Solar Observatory, New Jersey Institute of Technology, 40386 North Shore Lane, Big Bear City, CA 92314, USA}
\email{haimin.wang@njit.edu}

\author[orcid=0000-0001-6913-1330, gname='Manolis',sname='Georgoulis']{Manolis K. Georgoulis}
\affiliation{Johns Hopkins University Applied Physics Laboratory, 
11100 Johns Hopkins Road, Laurel, MD 20723, USA}
\email{manolis.georgoulis@jhuapl.edu}

\author[orcid=0009-0008-7623-0140, gname='Ying', sname='Wang']{Ying Wang}
\affiliation{Institute for Space Weather Sciences, New Jersey Institute of Technology, University Heights, Newark, NJ 07102, USA}
\affiliation{Department of Physics, New Jersey Institute of Technology, University Heights, Newark, NJ 07102, USA}
\email{yw26@njit.edu}

\author[orcid=0000-0001-6460-408X, gname='Haodi', sname='Jiang']{Haodi Jiang}
\affiliation{Department of Computer Science, Sam Houston State University, Huntsville, TX 77341, USA}
\email{haodi.jiang@shsu.edu}

\author[orcid=0009-0002-8167-7947, gname='Jialiang', sname='Li']{Jialiang Li}
\affiliation{Institute for Space Weather Sciences, New Jersey Institute of Technology, University Heights, Newark, NJ 07102, USA}
\affiliation{Department of Computer Science, New Jersey Institute of Technology, University Heights, Newark, NJ 07102, USA}
\email{jl2356@njit.edu}

\begin{abstract}

Photospheric vector magnetograms provide 
essential information for understanding solar magnetic structures and solar eruptive events. 
However, continuous observations of transverse magnetic fields are limited by
instrumental  
limitations,
particularly in early observatories. 
In this work, we propose DeepMag, 
a new deep learning model for reconstructing transverse magnetic field components
$B_{x}$, $B_{y}$ of 
solar 
active regions (ARs) 
close to the  
disk center
using line-of-sight (LOS) magnetograms and H$\alpha$ observations with uncertainty estimation
in the Helioprojective Cartesian (HPC) coordinate system,
where $B_z$ represents the LOS magnetogram.
First, we train DeepMag using 
the Helioseismic and Magnetic Imager (HMI) $B_{z}$ magnetograms 
and the Kanzelhöhe Solar Observatory (KSO) H$\alpha$ observations, 
and test it on 
the Michelson Doppler Imager (MDI) LOS magnetograms.
Then, we investigate the generalization capability of DeepMag by testing it 
on additional data from 
the Mees Solar Observatory, 
the Big Bear Solar Observatory, 
and the Global Oscillation Network Group. 
Finally, we pursue physics-based analysis of DeepMag-generated data 
by calculating physical parameters 
and performing nonlinear force-free field extrapolation on the generated 
data, comparing
the results with those obtained from the corresponding 
observed/true data. 
To encourage our model to learn physically meaningful 
knowledge
from 
$B_{z}$ magnetograms and
H$\alpha$ observations, 
we design a neural network architecture 
dedicated to vector magnetic field reconstruction 
and adopt a physics-guided loss function for model optimization. 
Extensive experiments demonstrate the effectiveness and generalizability of the DeepMag model, 
suggesting that it is a feasible tool for reconstructing vector magnetic fields of solar ARs.

\end{abstract}

\section{Introduction} 
\label{sec:intro}

Photospheric vector magnetograms are essential for investigating the physical mechanisms underlying solar activity. 
They allow for the characterization of magnetic topology of solar active regions 
\citep{2000ssma.book.....S}, 
observation of flux emergence and cancellation
\citep{2011ApJ...740...82L}, 
and analysis of the storage and dissipation of magnetic energy 
associated with solar flares
\citep{2002A&ARv..10..313P}.
However, due to instrumental and observational limitations, 
stable and continuous measurements of the full magnetic field vector 
were not consistently available in earlier observing periods. 
Historical datasets contain mainly line-of-sight (LOS) magnetograms,
which only capture the projected magnetic component along 
the observer’s viewing direction 
and therefore provide incomplete information about the full magnetic configuration. 
In contrast, vector magnetograms 
allow
direct investigation of key non-potential properties 
such as magnetic shear, electric currents, 
and helicity-related proxies, thus
providing more physically meaningful constraints 
for coronal magnetic field extrapolation 
\citep{2014SoPh..289.3549B, 2014A&ARv..22...78W}. 
As a result, extending historical LOS observations to reliable vector magnetic fields is 
important
for enabling comprehensive magnetic analysis over long-term solar data archives.

\subsection{Objective of Our Work}

In recent years, machine learning
has attracted growing attention in the heliophysics community.
In particular, deep learning, a subfield of machine learning, 
has been widely used in
heliophysics research, on topics such as
solar image analysis \citep{2023A&A...677A.121Y, 2024A&A...686A.285R, 2024ApJS..272...18S},
solar image super-resolution \citep{2024SoPh..299...36X, 2025ApJ...980..228L, 2025A&A...697A.110X},
solar eruption prediction \citep{2025SpWea..2304424H,
2025ApJS..280...54N,2025ApJ...981...37Z},
and space weather forecasting \citep{2024ApJS..271...29A}.
However, 
increasing evidence indicates that machine learning methods 
often focus on learning statistical patterns within ground-truth data,
rather than capturing the underlying physical relationships 
between input data and ground-truth targets 
\citep{2019SpWea..17.1166C, 2024ApJS..271...46M, 2024RAA....24j5010Z}.
To address this issue, various strategies have been developed.
For example,
\citet{2022SpWea..2002985L} 
embedded physical knowledge 
as prior information within a machine learning model.
\citet{2024ApJS..271...46M}  
introduced
physics-based quantities into the loss function
of a deep learning model, allowing the model to balance 
statistical pattern learning
with physically meaningful characterization.

In this work, we target 
synthesizing the full photospheric vector magnetic field
of solar active regions (ARs)
by jointly exploiting complementary information from
$B_{z}$ magnetograms  
and H$\alpha$ observations.
We propose a 
physics-guided
deep learning model, named DeepMag,
to accomplish our goal, where DeepMag accepts, as input,
$B_{z}$ or $B_{LOS}$ magnetograms 
(i.e., the LOS components of magnetic fields)
and H$\alpha$ images 
and produces, as output, predicted vector magnetograms.
H$\alpha$ observations can be used as 
good proxies
for mapping the orientation and topology of the magnetic field 
through fibrils and filaments \citep{1971SoPh...19...59F,1997ApJ...486..534M,
1998SoPh..182..107M,
2011A&A...527L...8D}.
Consequently, H$\alpha$ provides valuable contextual cues 
that assist our model in inferring 
magnetic structures 
that are not directly observable from photospheric $B_{LOS}$ alone.
LOS magnetograms are obtained from
the Michelson Doppler Imager (MDI) 
on board the Solar and Heliospheric Observatory (SOHO),
which
measures the LOS magnetic field using the
Ni~\textsc{i} absorption line at $\lambda_0 \approx 6768~\text{\AA}$
\citep{SOHO, MDI}. 
The ground-truth vector
magnetograms used for our model training 
are obtained from the Helioseismic and Magnetic Imager (HMI) 
on board the Solar Dynamics Observatory (SDO), 
which measures the photospheric magnetic field 
using the Fe~\textsc{i} absorption line at $\lambda_0 \approx 6173~\text{\AA}$
\citep{SDO, HMI}.
Although MDI offers long-term synoptic LOS magnetograms, 
it does not provide vector magnetic field measurements. 
We attempt to
reconstruct photospheric vector magnetograms from 
MDI 
LOS
observations, 
thereby enabling vector-field analysis on
historical MDI datasets where transverse components 
are
unavailable.

\subsection{Overview of Our Approach}
Our approach is to use a 
training-deployment strategy 
in which our DeepMag model 
is trained on HMI 
$B_{z}$
data and then transferred to MDI LOS data. 
This strategy is supported by
comparable physical properties
between the two 
types of data:
both the HMI Fe~\textsc{i}~6173~\text{\AA} line 
and the MDI Ni~\textsc{i} ~6768~\text{\AA} line 
are photospheric absorption lines, 
and their magnetic signals predominantly originate from closely located atmospheric layers,
where the formation heights of the two lines differ by 
approximately 25 km \citep{MDI, 2011SoPh..271...27F, HMI}.
Consequently, the MDI LOS magnetic field 
can serve as a practical surrogate
for the vertical component $B_{z}$ of HMI, 
making it feasible to deploy the HMI-trained model 
on MDI observations for vector magnetic field reconstruction.
During training, 
H$\alpha$ observations are used as supplementary information 
for magnetic field reconstruction, 
enabling our model to learn the photospheric transverse magnetic field components 
by jointly exploiting 
the chromospheric plasma structures
traced by H$\alpha$ intensity 
and the photospheric 
$B_{z}$ information.
To further encourage our model to learn 
physically meaningful magnetic field distributions, 
we adopt a twofold strategy: 
(1) designing a neural network architecture  
dedicated to
vector magnetic field reconstruction, 
and 
(2) employing a physics-guided loss function
by
incorporating selected physics-related characteristics 
into the loss function 
for model optimization.
During inference/testing, the trained DeepMag model
accepts, as input,
an MDI LOS magnetogram 
together with an
H$\alpha$ image, and predicts, as output,
$B_{x}$, $B_{y}$, $B_{z}$ magnetograms
in the Helioprojective Cartesian (HPC) coordinate system,
where $B_z$ represents the LOS magnetogram.
We also implement a 
Monte Carlo dropout sampling
technique to 
estimate
predictive uncertainty.

We evaluate the performance of 
our DeepMag model using 
four metrics: 
the mean absolute error (MAE; \citealt{sen1990regression}),
the structural similarity index measure (SSIM; \citealt{1284395}), 
the peak signal-to-noise ratio (PSNR; \citealt{pratt2007digital}) and
the correlation coefficient (CC; \citealt{pearson1895note}), 
and compare DeepMag with 
two baseline methods.
In addition, we assess the generalizability of DeepMag 
across different observational datasets. 
To validate the synthetic vector magnetograms 
generated by DeepMag, 
we design two experiments. 
In the first experiment, we construct a 
time-series 
of synthetic vector magnetograms for a selected AR, 
from which physical parameters are 
calculated
and compared with those derived from 
observed data.
In the second experiment, we perform nonlinear 
force-free field (NLFFF) extrapolation \citep{2004SoPh..219...87W}
on a synthetic vector magnetogram 
and 
its corresponding observed magnetogram, respectively,
and compare the NLFFF results.
We will see that the DeepMag resembles the ground truth reasonably well, under several criteria.

The remainder of this paper is organized as follows.
Section \ref{sec:data} 
describes the data used 
for DeepMag model training and testing.
Section \ref{sec:method} presents
the architecture of DeepMag and explains how it works.
Section \ref{sec:m_eva} 
evaluates the performance of 
the DeepMag model
along with four case studies. 
Section \ref{sec:cs} 
assesses the generalizability of 
the model 
across  
different observational datasets. 
Section \ref{sec:p_val} conducts the physical analysis 
and validation 
of the model. 
Section \ref{sec:dis} presents a discussion.
Section \ref{sec:con} concludes the paper.

\section{Data Collection and Preprocessing} 
\label{sec:data}

We collect full-disk vector magnetograms
of SDO/HMI from
the Joint Science Operations Center (JSOC).\footnote{ \label{fn:jsoc} \url{https://jsoc.stanford.edu/}}
For each full-disk vector magnetogram, we download its files from the
{\tt hmi.B\_720s} series of JSOC,
which provides magnetic-field measurements in an HPC-aligned observer-based 
coordinate system,
including
the total magnetic field strength ($B$),
the inclination angle ($\theta$),
the azimuth angle ($\phi$), 
the disambig file,
and the conf\_disambig file.
We use the last two files to
disambiguate the azimuth angle.
Then, we convert 
$B$,
$\theta$,
$\phi$
to
$B_{x}$,
$B_{y}$,
$B_{z}$ components 
using the formulas
\citep{2026NatSD..13..279L}:
\begin{equation}
B_x = B \times \sin\theta \times \sin\phi, \qquad
B_y = B \times \sin\theta \times \cos\phi, \qquad
B_z = B \times \cos\theta,
\label{eq:s_to_c}
\end{equation}
\noindent
where $\phi = 0^\circ$ corresponds to solar north
in the {\tt hmi.B\_720s} data used here.
Each of the 
$B_{x}$,
$B_{y}$,
$B_{z}$ components has a dimension of 
$4,096 \times 4,096$ pixels.
We use the HMI data from
January 2016 to September 2025 for model training and 
use the HMI data from
April 2010 to April 2011 for model testing.
Furthermore, we collect 
full-disk LOS magnetograms of SOHO/MDI
from the 
{\tt mdi.fd\_M\_96m\_lev182} series of JSOC,
and use the MDI data from April 2010 to April 2011
for additional model testing,
where each full-disk LOS magnetogram has a dimension of
$1,024 \times 1,024$ pixels.
During the period from April 2010 to April 2011,
both HMI and MDI data 
are available, which makes immediate comparisons possible.
As described in Section \ref{sec:intro},
the input to our model contains H$\alpha$ images
in addition to magnetograms.
We collect 
full-disk H$\alpha$ images from the Kanzelhöhe Solar Observatory 
\citep[KSO;][]{2021SoPh..296..164P} data archive.\footnote{\url{https://cesar.kso.ac.at/}}
Each full-disk H$\alpha$ image has 
approximately $2,048 \times 2,048$ pixels.
Finally, we retrieve Solar Region Summary (SRS) reports from 
NOAA’s Space Weather Prediction Center (SWPC)\footnote{\url{https://www.swpc.noaa.gov/}}
and use the SRS reports to determine AR positions
in H$\alpha$ images and magnetograms for 
co-alignment purposes.
To avoid projection effects, 
we only consider ARs close to the disk 
center, excluding ARs that are 
beyond $45^\circ$ east-west from
the central meridian.

\begin{table*}[t]
\centering
\caption{Summary of the Data Used for DeepMag Model Training and Testing}
\label{tab:data_summary}
\renewcommand{\arraystretch}{1.15}
\begin{tabular}{ccccc}
\hline
\textbf{Usage} & \textbf{No. of ARs} & \textbf{No. of Samples}\textsuperscript{a} 
& \textbf{Input Images} & \textbf{Time (UT)} \\
\hline
\multirow{2}{*}{Training} & \multirow{2}{*}{1,420} & \multirow{2}{*}{18,978}
 & HMI $B_{z}$  & \multirow{2}{*}{Jan 2016 -- Sep 2025} \\
 &&& KSO H$\alpha$  &  \\
\hline
\multirow[b]{2}{*}{Testing} 
& \multirow{2}{*}{75} & \multirow{2}{*}{371\textsuperscript{b}}
 & HMI $B_{z}$  & \multirow{2}{*}{Apr 2010 -- Apr 2011} \\
 &&& KSO H$\alpha$  &  \\
 \cline{2-5}
\multirow[t]{2}{*}{(Overall)} 
 & \multirow{2}{*}{75} & \multirow{2}{*}{371\textsuperscript{b}}
 & MDI LOS  & \multirow{2}{*}{Apr 2010 -- Apr 2011} \\
 &&& KSO H$\alpha$  &  \\
 \hline
 \multirow[b]{4}{*}{Testing} 
  & \multirow{2}{*}{NOAA 14347\textsuperscript{c}} & \multirow{2}{*}{1}
 & HMI $B_{z}$  & \multirow{2}{*}{09:12:00 on 22 Jan 2026} \\
 &&& KSO H$\alpha$  &   \\
 \cline{2-5}
  & \multirow{2}{*}{NOAA 14324\textsuperscript{c}} & \multirow{2}{*}{1}
 & HMI $B_{z}$  & \multirow{2}{*}{08:00:00 on 1 Jan 2026} \\
 &&& KSO H$\alpha$  &   \\
 \cline{2-5}
 \multirow[t]{4}{*}{(Case Studies)} 
 & \multirow{2}{*}{NOAA 11101\textsuperscript{c}} & \multirow{2}{*}{1}
 & MDI LOS  & \multirow{2}{*}{09:36:00 on 2 Sep 2010}  \\
 &&& KSO H$\alpha$  &   \\
 \cline{2-5}
 & \multirow{2}{*}{NOAA 11169\textsuperscript{c}} & \multirow{2}{*}{1}
 & MDI LOS  & \multirow{2}{*}{09:36:00 on 9 Mar 2011}  \\
 &&& KSO H$\alpha$  &   \\
 \cline{2-5}
\hline
\end{tabular}

\begin{threeparttable}
    \flushleft ~\textbf{Notes.}
    \begin{tablenotes}
        \small   
    \item[a] Each sample contains
    an HMI $B_z$ (or MDI LOS) magnetogram and
    a KSO H$\alpha$ image
    as input
    to our DeepMag model,
    and the corresponding HMI $B$, $\theta$,
    and $\phi$ images as the ground truth/label of the sample.
    \item[b] These 371 testing samples from HMI and MDI are nearly simultaneous 
    and the predicted vector magnetograms for HMI
    (MDI, respectively)
    are compared against the ground truth of HMI, to evaluate how our model performs in the HMI (MDI, respectively) era.
    Note that the 18,978 HMI training samples are taken from a period that is different from the period for the 371 HMI testing samples, and hence the HMI training set and HMI test set are disjoint, without data leakage.
    \item[c] One sample from each of the active regions NOAA 14347, 14324, 11101, and 11169 is selected for case studies. These ARs are representatives of simple and complex active regions
    in HMI and MDI eras used to demonstrate the effectiveness of our model on 
    diverse active regions.
    \end{tablenotes}
\end{threeparttable}
\end{table*}

A sample used in our study contains
five co-aligned 
images
of an AR, including
(i) an HMI $B_{z}$ (or an MDI LOS) magnetogram,
(ii) an H$\alpha$ image,
(iii) a $B$ component,
(iv) a $\theta$ component,
and 
(v) a $\phi$ component.
To obtain a sample from an AR,
we perform 
spatial alignment of nearly simultaneous
full-disk images of
HMI $B_{z}$ (or MDI LOS),
H$\alpha$,
$B$,
$\theta$ and
$\phi$,
and resize the co-alignment of images to the MDI 
spatial resolution.
We then use the SRS reports to locate the ARs on 
the co-aligned full-disk images.
For each AR, we crop and extract a sample from the AR location.
The cropped HMI $B_{z}$ (or MDI LOS) magnetogram and H$\alpha$ image
in the sample
are used as input to our DeepMag model, and
the cropped $B$, $\theta$ and $\phi$ images
in the sample
are used as the label (i.e., ground truth) for the sample.
These cropped co-aligned images (i.e., samples) have a dimension of $128 \times 128$ where the frequency of samples is fixed at 60 minutes for the training set and
96 minutes for the test set. 
When the lifetime of an AR spans several days, multiple samples are cropped and
extracted from the AR. 
In addition, we collect samples from four specific ARs and
use them in case studies. 
Table \ref{tab:data_summary} summarizes the data used for 
DeepMag model
training and testing, including the data used in the four case studies. 
Note that the time points at which the 
371 testing samples
in the HMI era are collected are the same as the time points
at which the 
371 testing samples
in the MDI era are collected.
For both the HMI testing 
samples
and the MDI testing
samples,
their corresponding ground truth labels are the same, which are taken from HMI due to the lack of vector field components in MDI.
We emphasize that DeepMag's output and comparisons 
always take place at MDI spatial resolution, 
so processing of HMI data always follows a 
$4 \times 4$ data binning 
(i.e., from $\sim 0.5\arcsec$/pixel 
to $\sim 2\arcsec$/pixel).

\section{Methodology} \label{sec:method}

\subsection{Workflows and Architecture of DeepMag}

\begin{figure*}
  \centerline{
    \includegraphics[width=1.0\textwidth]{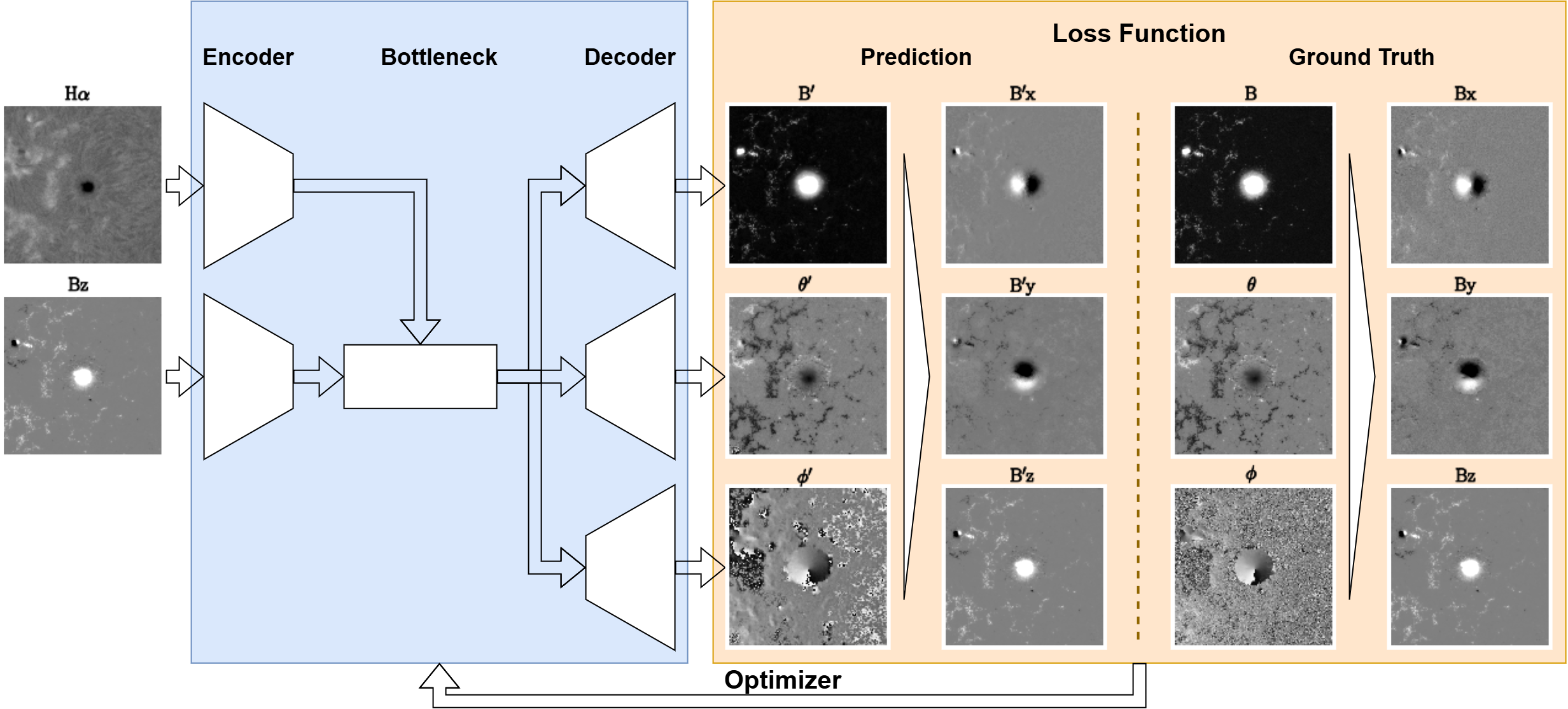}
  }
  \vspace{-0.0\textwidth}
  \caption{Workflow for training the DeepMag model.
  The model accepts, as input, 
  a pair of co-aligned KSO H$\alpha$ image and 
  HMI $B_{z}$ magnetogram of an AR,
  and predicts, as output,
  the total magnetic field strength $B^{\prime}$, 
  inclination angle $\theta^{\prime}$, 
  and azimuth angle $\phi^{\prime}$. 
  The predictions are converted to 
  $B_{x}^{\prime}$, $B_{y}^{\prime}$ and $B_{z}^{\prime}$ magnetograms.
  The label/ground truth
  contains co-aligned 
  HMI $B$, 
  $\theta$, and $\phi$, which are also converted to
  $B_{x}$, $B_{y}$, $B_{z}$.
  The six predicted/generated images $B^{\prime}$, $\theta^{\prime}$, $\phi^{\prime}$, $B_{x}^{\prime}$, $B_{y}^{\prime}$ and $B_{z}^{\prime}$ 
  are compared with the six 
  true
  images
  $B$, $\theta$, $\phi$, $B_{x}$, $B_{y}$ and $B_{z}$
for loss optimization.}
  \label{fig:flow}
\end{figure*}

Figure \ref{fig:flow} shows the workflow 
for training the DeepMag model.
The model accepts, as input, 
a pair of
co-aligned 
KSO H$\alpha$ image
and HMI $B_{z}$ magnetogram of an AR.
The two input images are
processed by 
two separate encoders,
namely the H$\alpha$ encoder and the $B_{z}$ encoder, respectively,
and then fused in a bottleneck module
through a gating mechanism. 
Next, the bottleneck representation
is passed to three mutually independent decoders, 
which respectively predict, as output, 
the total magnetic field strength ($B^{\prime}$), 
inclination angle ($\theta^{\prime}$), 
and azimuth angle ($\phi^{\prime}$).
The three predicted results are converted to
$B_{x}^{\prime}$,
$B_{y}^{\prime}$,
and
$B_{z}^{\prime}$
using the formulas in Equation (\ref{eq:s_to_c}).
The label/ground truth contains
co-aligned 
HMI $B$, $\theta$, and $\phi$
components,
which are also converted to true
$B_{x}$,
$B_{y}$,
and
$B_{z}$
using the formulas in Equation (\ref{eq:s_to_c}).
The six predicted/generated components 
$B^{\prime}$, 
$\theta^{\prime}$,
$\phi^{\prime}$,
$B_{x}^{\prime}$,
$B_{y}^{\prime}$,
$B_{z}^{\prime}$
are compared with
the six true components
$B$, $\theta$, $\phi$,
$B_{x}$,
$B_{y}$,
$B_{z}$ 
for loss computation, 
and the resulting losses are used to optimize the model.

\begin{figure*}
  \centerline{
    \includegraphics[width=0.95\textwidth]{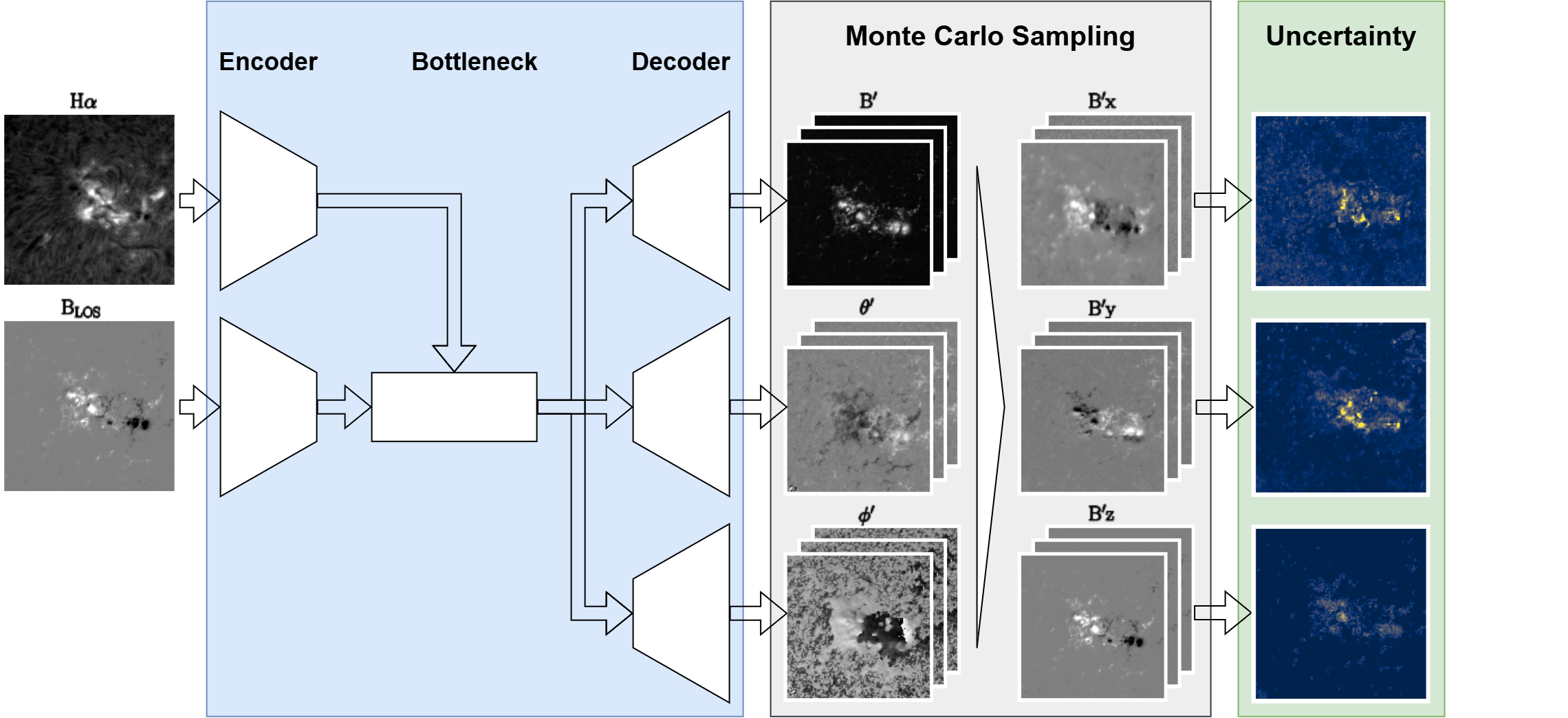}
  }
  \vspace{-0.0\textwidth}
  \caption{Workflow for testing the DeepMag model.
  The trained model 
  accepts, as input, 
  a pair of
  co-aligned 
  KSO H$\alpha$ image 
  and MDI $B_{LOS}$
  (or HMI $B_{z}$) magnetogram of an AR,
  and predicts, as output,
  the total magnetic field strength ($B^{\prime}$), 
  inclination angle ($\theta^{\prime}$), 
  and azimuth angle ($\phi^{\prime}$).
  The three predicted results are converted to
  $B_{x}^{\prime}$,
  $B_{y}^{\prime}$,
  and
  $B_{z}^{\prime}$.
  Monte Carlo dropout sampling
  (Section \ref{sec_unc})
  is used to
  estimate
  predictive uncertainty.}
  \label{fig:flow_test}
\end{figure*}

Figure \ref{fig:flow_test} shows the workflow 
for testing the DeepMag model.
The trained model accepts, as input, 
a pair of
co-aligned 
KSO H$\alpha$ image 
and MDI $B_{LOS}$
(or HMI $B_{z}$) magnetogram of an AR,
and predicts, as output,
the total magnetic field strength ($B^{\prime}$), 
inclination angle ($\theta^{\prime}$), 
and azimuth angle ($\phi^{\prime}$).
The three predicted results are converted to
$B_{x}^{\prime}$,
$B_{y}^{\prime}$,
and
$B_{z}^{\prime}$
using the formulas in Equation (\ref{eq:s_to_c}).
Monte Carlo dropout sampling
(explained in some detail in Section \ref{sec_unc})
is used to 
estimate 
predictive uncertainty,
producing uncertainty maps
for 
$B_{x}^{\prime}$,
$B_{y}^{\prime}$,
and
$B_{z}^{\prime}$, respectively.

DeepMag adopts a U-Net-like architecture \citep{Falk2019}, 
which
contains two encoders
(i.e., the H$\alpha$ encoder and the $B_{z}$ encoder), 
a bottleneck module and three decoders.
Skip connections are established between the 
$B_{z}$ encoder 
and 
each of the three decoders
to effectively preserve 
and transmit structural information in the input 
$B_{z}$ magnetogram. 
Before entering the encoders, 
each of the two input images
(H$\alpha$ and HMI $B_{z}$/MDI $B_{LOS}$)
is first processed by an input module 
containing a two-dimensional (2D) convolutional layer 
with a kernel size of $7 \times 7$, 
which expands the feature channel to 64.

Each encoder comprises three downsampling stages.
In each downsampling stage,
we use four identical residual blocks (ResBlocks) 
for feature reduction and a
2D convolutional layer for downsampling operation. 
Each ResBlock is made up of three 
2D convolutional layers 
with a dropout rate of 0.25.
The three convolutional layers employ kernel sizes of 
$1 \times 1$, $3 \times 3$, and $1 \times 1$, respectively.
The number of feature channels 
is reduced to one-quarter of the original dimension 
by the first convolutional layer 
and restored to its original size by the final convolutional layer.
The 2D convolutional layer for downsampling operation
employs a kernel size of $2 \times 2$ and a stride of $2 \times 2$, 
while the number of feature channels is doubled.
The number of feature channels in the output stream of the H$\alpha$ encoder 
is twice that of the $B_{z}$ encoder. 

At the entrance of the bottleneck module, 
feature fusion is performed through a gating mechanism, 
in which half of the H$\alpha$ feature maps are concatenated, 
while the other half are average-pooled 
and multiplicatively combined with the $B_{z}$ feature stream.
The channel number of the result is halved 
by a 2D convolutional layer with a kernel size of $1 \times 1$. 
The fused representation is then processed by 
six ResBlocks to produce the bottleneck output.

Each decoder comprises three upsampling stages.
In each upsampling stage,
we use a
2D transposed convolutional layer for upsampling operation,
a 2D convolutional layer 
with a kernel size of $1 \times 1$  
for skip connections, 
and four ResBlocks for feature expansion.
The 2D transposed convolutional layer 
with a kernel size of $2 \times 2$ 
upsamples the input feature maps 
while reducing the number of feature channels by half. 
The upsampled features are then concatenated with the corresponding feature maps 
from the encoder via skip connections.

Finally, the decoder output is passed through an output module 
consisting of a 
2D convolutional layer with a kernel size of $1 \times 1$, 
which reduces the feature channel to one and produces the final predictions,
including
the total magnetic field strength ($B^{\prime}$), 
inclination angle ($\theta^{\prime}$),
and azimuth angle ($\phi^{\prime}$).
Table \ref{tab:deepmag_arch} summarizes the configuration details of the DeepMag model.

\begin{table}
\centering
\caption{Configuration Details of the DeepMag Model}
\label{tab:deepmag_arch}
\renewcommand{\arraystretch}{1.15}
\begin{tabular}{lll}
\hline
\textbf{Module} & \textbf{Structure} & \textbf{Channels} \\
\hline
Input & Conv $\times1$ &  $1 \rightarrow 64$ \\
\hline
Encoder Downsample Stage 1 & ResBlock $\times4$, Conv $\times1$ & $64 \rightarrow 128$ \\
Encoder Downsample Stage 2 & ResBlock $\times4$, Conv $\times1$ & $128 \rightarrow 256$ \\
Encoder Downsample Stage 3 & ResBlock $\times4$, Conv $\times1$ & $256 \rightarrow 512/1024$ \\
\hline
Bottleneck Fusion & Concatenation, AvgPool, Conv $\times1$ & $512/1024 \rightarrow 512$ \\
Bottleneck Projection & ResBlock $\times6$ & $512 \rightarrow 512$ \\
\hline
Decoder Upsample Stage 1 & TransposeConv $\times1$, Conv $\times1$, ResBlock $\times4$ & $512 \rightarrow 256$ \\
Decoder Upsample Stage 2 & TransposeConv $\times1$, Conv $\times1$, ResBlock $\times4$ & $256 \rightarrow 128$ \\
Decoder Upsample Stage 3 & TransposeConv $\times1$, Conv $\times1$, ResBlock $\times4$ & $128 \rightarrow 64$ \\
\hline
Output & Conv $\times 1$ & $64 \rightarrow 1$ \\
\hline
\end{tabular}
\end{table}

\subsection{Physics-guided Loss Function} \label{sec:method_loss}

We formulate the learning objective as a multi-term composite loss to jointly supervise the predicted 
total magnetic field strength 
and angular components.
Let $B^{\prime}$
denote the predicted total magnetic field strength.
Let $\theta^{\prime}\in[0,\pi]$, $\phi^{\prime}\in[0,2\pi]$ 
denote the predicted inclination and azimuth angles, respectively. The corresponding ground-truth labels are $B$, $\theta$, and $\phi$.

To focus learning on areas with
high magnetic flux density,
we introduce a mask $\mathbf{M}$
derived from the true total magnetic field strength $B$
where
\begin{equation}
\mathbf{M}_{ij}=
\begin{cases}
1 & \mbox{if  $B_{ij}>150$ G}\\
0.15 & \text{otherwise}
\end{cases}
\end{equation}
for any position $(i, j)$ on a magnetic component.
Thus, our DeepMag model mainly 
pays attention to
strong magnetic field areas
whose strengths are
above a threshold
when optimizing model parameters.
Our threshold of choice is 150 G, 
similar to multiple previous studies
\citep{2007ApJ...655L.117S, 2021ApJ...915...38C, 2026ApJS..284....2C}.

Given a predicted magnetic component $X$
 $\in$
\{$B^{\prime}$, $\theta^{\prime}$, $\phi^{\prime}$, $B_{x}^{\prime}$, $B_{y}^{\prime}$, $B_{z}^{\prime}$\}
and the corresponding true magnetic component $Y$
$\in$
\{$B$, $\theta$, $\phi$, $B_{x}$, $B_{y}$, $B_{z}$\}, 
the masked mean absolute error (MAE) loss is defined as
\begin{equation}
\mathcal{L}_{\mathrm{MAE}}(X,Y;\mathbf{M})
=
\frac{1}{L \times W}
\sum_{i=1}^{L}\sum_{j=1}^{W}
\mathbf{M}_{ij}\times
\left|X_{ij}-Y_{ij}\right|,
\end{equation}
where $L$ and $W$ are the linear dimensions 
(length and width, respectively) of each magnetic component map.
To take into account the structural differences between two 
magnetic component maps,
we introduce a masked structural dissimilarity index measure (SDIM) loss:
\begin{equation}
\mathcal{L}_{\mathrm{SDIM}}(X,Y;\mathbf{M})
=
1-
\frac{(2 \times \mu_X^{\mathbf{M}} \times \mu_Y^{\mathbf{M}}+C_1)
      (2 \times \sigma_{XY}^{\mathbf{M}}+C_2)}
     {\left[(\mu_X^{\mathbf{M}})^2+(\mu_Y^{\mathbf{M}})^2+C_1\right]
      \left[(\sigma_X^{\mathbf{M}})^2+(\sigma_Y^{\mathbf{M}})^2+C_2\right]},
\end{equation}
where $\mu_X^{\mathbf{M}} = \frac{1}{L \times W} \sum_{i=1}^{L}\sum_{j=1}^{W} M_{ij}X_{ij}$ 
and $\mu_Y^{\mathbf{M}} = \frac{1}{L \times W} \sum_{i=1}^{L}\sum_{j=1}^{W} M_{ij}Y_{ij}$ 
denote the mask-weighted means of $X$ and $Y$, respectively; 
$(\sigma_X^{\mathbf{M}})^2$ and $(\sigma_Y^{\mathbf{M}})^2$ 
are the corresponding mask-weighted variances; 
and $\sigma_{XY}^{\mathbf{M}}$ 
is the mask-weighted covariance between $X$ and $Y$. 
$C_1$ and $C_2$ are constants to
stabilize the division 
when the denominator is close to zero. 
In this study, we set $C_1=0.0001$ and $C_2=0.0009$.

To optimize DeepMag from multiple physical perspectives, 
we construct a physics-guided loss function composed of several complementary terms, 
each designed to constrain a distinct aspect of the reconstructed magnetic field.
First, in a spherical system, 
the total magnetic field term is a compound loss combining masked MAE and masked SDIM:
\begin{equation}
\mathcal{L}_1
=
\frac{1}{2}
\left(
\mathcal{L}_{\mathrm{MAE}}(B^{\prime},B;\mathbf{M})
+
\mathcal{L}_{\mathrm{SDIM}}(B^{\prime},B;\mathbf{M})
\right).
\end{equation}
Directly computing the loss on the angular values 
fails to account for the inherent periodicity of the angular variables.
To address this issue, 
we treat angles using a sine--cosine embedding.
For the inclination angle $\theta$, we define the trigonometric loss as
\begin{equation} 
\mathcal{L}_2 = \mathcal{L}_{\mathrm{MAE}} (\sin\theta^{\prime},\sin\theta;\mathbf{M}), \qquad \mathcal{L}_3 = \mathcal{L}_{\mathrm{MAE}} (\cos\theta^{\prime},\cos\theta;\mathbf{M}). 
\end{equation}
Similarly, for the azimuth angle $\phi$, we define
\begin{equation} 
\mathcal{L}_4 = \mathcal{L}_{\mathrm{MAE}} (\sin\phi^{\prime},\sin\phi;\mathbf{M}), \qquad \mathcal{L}_5 = \mathcal{L}_{\mathrm{MAE}} (\cos\phi^{\prime},\cos\phi;\mathbf{M}). 
\end{equation}

Second, to enforce physical consistency between the spherical components and the Cartesian components, 
we convert the vector field components 
$B^{\prime},\theta^{\prime},\phi^{\prime}$ 
to $B^{\prime}_x,B^{\prime}_y,B^{\prime}_z$ using 
the formulas in Equation \eqref{eq:s_to_c}.
Given the ground-truth Cartesian components 
$B_x,B_y,B_z$, we define three compound reconstruction losses:
\begin{equation}
\mathcal{L}_6
=
\frac{1}{2}
\left(
\mathcal{L}_{\mathrm{MAE}}(B^{\prime}_x,B_x;\mathbf{M})
+
\mathcal{L}_{\mathrm{SDIM}}(B^{\prime}_x,B_x;\mathbf{M})
\right),
\end{equation}
\begin{equation}
\mathcal{L}_7
=
\frac{1}{2}
\left(
\mathcal{L}_{\mathrm{MAE}}(B^{\prime}_y,B_y;\mathbf{M})
+
\mathcal{L}_{\mathrm{SDIM}}(B^{\prime}_y,B_y;\mathbf{M})
\right),
\end{equation}
\begin{equation}
\mathcal{L}_8
=
\frac{1}{2}
\left(
\mathcal{L}_{\mathrm{MAE}}(B^{\prime}_z,B_z;\mathbf{M})
+
\mathcal{L}_{\mathrm{SDIM}}(B^{\prime}_z,B_z;\mathbf{M})
\right).
\end{equation}

Third, to further enforce spatial coherence of the reconstructed components, 
we use the gradient information of the vector magnetograms to optimize DeepMag.
Since calculating the gradient directly on the original magnetograms can amplify the uncertainty,
we apply the average pooling with a kernel size of $4 \times 4$, 
converting $X$, $Y$ and $\mathbf{M}$ with a shape of $128 \times 128$
to $P(X)$, $P(Y)$ and $P(\mathbf{M})$ with a shape of $32 \times 32$.
We compute the spatial gradients $\nabla_x$ and $\nabla_y$
along the horizontal ($x$) and vertical ($y$) directions:
\begin{equation} 
\left(\nabla_x X\right)_{ij} = X_{i,j+1}-X_{i,j}, \quad 
\left(\nabla_y X\right)_{ij} = X_{i+1,j}-X_{i,j}, 
\end{equation}
\begin{equation} 
\left(\nabla_x Y\right)_{ij} = Y_{i,j+1}-Y_{i,j}, \quad 
\left(\nabla_y Y\right)_{ij} = Y_{i+1,j}-Y_{i,j}.
\end{equation}
We then define the gradient alignment losses for each component:
\begin{equation}
\mathcal{L}_9  = \mathcal{L}_{\mathrm{MAE}}(\nabla_x P(B^{\prime}_x), \nabla_x P(B_x);P(\mathbf{M})),\quad
\mathcal{L}_{10} = \mathcal{L}_{\mathrm{MAE}}(\nabla_y P(B^{\prime}_x), \nabla_y P(B_x);P(\mathbf{M})),
\end{equation}
\begin{equation}
\mathcal{L}_{11} = \mathcal{L}_{\mathrm{MAE}}(\nabla_x P(B^{\prime}_y), \nabla_x P(B_y);P(\mathbf{M})),\quad
\mathcal{L}_{12} = \mathcal{L}_{\mathrm{MAE}}(\nabla_y P(B^{\prime}_y), \nabla_y P(B_y);P(\mathbf{M})),
\end{equation}
\begin{equation}
\mathcal{L}_{13} = \mathcal{L}_{\mathrm{MAE}}(\nabla_x P(B^{\prime}_z), \nabla_x P(B_z);P(\mathbf{M})),\quad
\mathcal{L}_{14} = \mathcal{L}_{\mathrm{MAE}}(\nabla_y P(B^{\prime}_z), \nabla_y P(B_z);P(\mathbf{M})).
\end{equation}

Finally, we define the total training loss as the 
sum 
of all terms:
\begin{equation}
\mathcal{L}_{\mathrm{total}}
=
\sum_{k=1}^{14} \mathcal{L}_k.
\end{equation}
We use the 
AdamW optimizer \citep{loshchilov2019iclr-decoupled}
for model training. 
Table \ref{tab:training_hyperparameters}
summarizes the 
training conditions of DeepMag.

\begin{table}[t]
\centering
\caption{Training Conditions of the DeepMag Model}
\label{tab:training_hyperparameters}
\renewcommand{\arraystretch}{1.1}
\begin{tabular}{ccccc}
\hline
\textbf{Optimizer} & \textbf{Learning Rate} & \textbf{Weight Decay} & \textbf{Batch Size} & \textbf{Epoch} \\
\hline
AdamW & $5\times10^{-7}$ & $5\times10^{-7}$ & 32 & 10,000 \\
\hline
\end{tabular}
\end{table}

\subsection{Uncertainty Estimation}\label{sec_unc}

We estimate the predictive uncertainty by jointly considering three factors: 
input uncertainty,
model uncertainty, and 
label uncertainty.
The input uncertainty is incorporated into the Monte Carlo dropout sampling 
\citep{pmlr-v48-gal16}, 
where given an input testing sample,
our DeepMag model performs $T$
stochastic forward passes with different dropout masks, 
producing a set of prediction results.
(In the study presented here, $T$ = 50.)
For each forward pass $1 \leq t \leq T$,
we add Gaussian noise to each input image $I$:
\begin{equation}
I_{ij}^{(t)} = I_{ij} + 
\epsilon_{ij}^{(t)}, \quad 
\epsilon_{ij}^{(t)} \sim \mathcal{N}(0, s_{I}),
\label{input_uncertainty}
\end{equation}
where $I_{ij}$ is the pixel value located at position $(i, j)$
of the initial input image,
$I_{ij}^{(t)}$ denotes the pixel value 
located at position $(i, j)$
of the input image in the $t$th forward pass, and
$\epsilon_{ij}^{(t)}$ is the noise added to the pixel value located at position $(i, j)$ of the input image in the $t$th forward pass. 
$\mathcal{N}(0,s_I)$ denotes a Gaussian distribution with a mean of zero and a standard deviation of $s_I$.
For MDI LOS magnetograms, 
$s_{I}$ = 20 G \citep{MDI}.
For HMI $B_{z}$ magnetograms,
$s_{I}$ = 10 G
\citep{HMI}.
For KSO H$\alpha$ images, 
$s_{I}$ = 0.045 $\times p$
where $p$ represents
a pixel value of an H$\alpha$ image 
\citep{2022ApJ...924L..18X}.

The model uncertainty $m\sigma$ 
for each predicted/output image 
$O$
is calculated as:
\begin{equation}
m\sigma_{ij} = \sqrt{\frac{1}{T} \sum_{t=1}^{T} 
\left(O_{ij}^{(t)} - \frac{1}{T} \sum_{t=1}^{T} 
O_{ij}^{(t)} \right)^2},
\label{model_uncertainty}
\end{equation}
where $O_{ij}^{(t)}$ is the pixel value located at position $(i, j)$ 
of the output image in the $t$th forward pass with the
input image $I^{(t)}$ whose pixel values are defined in Equation (\ref{input_uncertainty}),
and $m\sigma_{ij}$ is the model uncertainty of the pixel 
located at position $(i, j)$ of the output image.
The total uncertainty $t\sigma$ 
of the output image is obtained by 
combining the model uncertainty $m\sigma$ in 
Equation (\ref{model_uncertainty})
and the label uncertainty $l\sigma$: 
\begin{equation}
t\sigma_{ij} = 
\sqrt{
(m\sigma_{ij})^2 + (l\sigma_{ij})^2},
\label{total_uncertainty}
\end{equation}
where 
$t\sigma_{ij}$ is the total uncertainty of the pixel 
located at position $(i, j)$ 
of the output image,
and
$l\sigma_{ij}$, representing 
the label uncertainty
of the pixel 
located at position 
$(i, j)$ of the output image, 
is approximated at 70 G for the vector field components $B_x$ and $B_y$ \citep{HMI},
Equation (\ref{total_uncertainty})
defines the value of each pixel
in a produced uncertainty map
(see Figure \ref{fig:flow_test}).

\section{Performance Evaluation of DeepMag} \label{sec:m_eva}

\subsection{Experimental Setup} \label{sec:metrics}

We conducted a series of experiments to evaluate the performance of DeepMag
and compare it with two baseline methods.
The evaluation metrics used in the experiments include
the mean absolute error (MAE; \citealt{sen1990regression}),
the structural similarity index measure (SSIM; \citealt{1284395}), 
the peak signal-to-noise ratio (PSNR; \citealt{pratt2007digital}),
and the Pearson correlation coefficient (CC; \citealt{pearson1895note}).

The MAE between two equal-sized magnetograms $A$ and $B$, each containing $n$ pixels, is computed as:
\begin{equation}
\mathrm{MAE}
=
\frac{1}{n}
\sum_{i=1}^{n}
\left|A_i-B_i\right|,
\end{equation}
where $A_i$ and $B_i$ denote the magnetic field strengths of the $i$th pixel in $A$ and $B$, respectively. 
The unit of MAE is gauss (G).
A lower MAE value indicates 
that $A$ is closer to $B$, 
with MAE = 0.0 G corresponding to two identical magnetograms.

The SSIM between $A$ and $B$ is calculated as:
\begin{equation}
\mathrm{SSIM} =
\frac{(2 \times \mu_A \times \mu_B + C_1)(2 \times \sigma_{AB} + C_2)}
{(\mu_A^2 + \mu_B^2 + C_1)(\sigma_A^2 + \sigma_B^2 + C_2)},
\end{equation}
where $\mu_A$ and $\mu_B$ denote the mean magnetic field strengths of $A$ and $B$, respectively, $\sigma_A^2$ and $\sigma_B^2$ are the corresponding variances, and $\sigma_{AB}$ represents their covariance. 
The covariance is computed as:
\begin{equation}
\sigma_{AB} = \frac{1}{n}\sum_{i=1}^{n}(A_i-\mu_A)(B_i-\mu_B).
\end{equation}
SSIM ranges from $-1$ to $1$, with larger values indicating higher similarity.

The CC between $A$ and $B$ is defined as:
\begin{equation}
\mathrm{CC} =
\frac{\sum_{i=1}^{n}(A_i-\mu_A)(B_i-\mu_B)}
{\sqrt{\sum_{i=1}^{n}(A_i-\mu_A)^2}
\sqrt{\sum_{i=1}^{n}(B_i-\mu_B)^2}}.
\end{equation}
The CC value also lies within $[-1,1]$, where higher values correspond to a stronger correlation. 
Scatter plots are used to visualize the correlation between $A$ and $B$, with points closer to the diagonal line $Y=X$ indicating a better 
correlation between $A$ and $B$.

The PSNR between $A$ and $B$ is computed as:
\begin{equation}
\mathrm{PSNR} = 10 \log_{10}\left(\frac{\mathrm{MAX}^2}{\mathrm{MSE}}\right),
\end{equation}
where $\mathrm{MAX}$ denotes the maximum magnetic field fluctuation in a magnetogram and is set to 4000 to include both positive and negative magnetic flux regions. 
The MSE is given by:
\begin{equation}
\mathrm{MSE} = \frac{1}{n}\sum_{i=1}^{n}(A_i-B_i)^2.
\end{equation}
The unit of PSNR is decibel (dB).
The higher PSNR values indicate a closer agreement between $A$ and $B$.
We use these metrics to compare 
the true vector field components
$B_{x}$, $B_{y}$
with 
the generated components
$B_{x}^{\prime}$,
$B_{y}^{\prime}$.

The two baseline methods are represented by
DeepMag-p and DeepMag-h, respectively.
Compared to the original DeepMag framework, 
DeepMag-p  
directly outputs the $B_{x}$ and $B_{y}$ components without using the
physics-guided loss function.
Instead, DeepMag-p adopts the L1 loss.
With DeepMag-h,
the input contains only 
$B_{z}$ (or $B_{LoS}$) without including
an H$\alpha$ image;
the other parts
of DeepMag-h
are the same as those of DeepMag.
Table \ref{tab:model_comparison} 
summarizes the
similarities and
differences between DeepMag and the two baseline methods.
All experiments were performed with MDI spatial resolution.

\begin{table}
\centering
\caption{
Similarities and Differences
of the Three Studied Models}
\label{tab:model_comparison}
\begin{tabular}{lcccc}
\toprule
\textbf{Model} &
\textbf{Input ($B_z$ or $B_{\mathrm{LOS}}$)} &
\textbf{Input (H$\alpha$)} &
\textbf{Output ($B$, $\theta$, $\phi$, $B_{x}$, $B_{y}$, $B_{z}$)} &
\textbf{Physics-guided Loss} \\
\midrule
DeepMag
& Yes
& Yes
& Yes
& Yes \\
DeepMag-p
& Yes
& Yes
& No\textsuperscript{a}
& No\textsuperscript{b} \\
DeepMag-h
& Yes
& No\textsuperscript{c}
& Yes
& Yes \\
\bottomrule
\end{tabular}

\begin{threeparttable}
    \flushleft ~\textbf{Notes.}
    \begin{tablenotes}
        \small
    \item[a] DeepMag-p outputs $B_x$ and $B_y$ only.
    \item[b] DeepMag-p uses the L1 loss for model optimization.
    \item[c] The input of DeepMag-h does not include an H$\alpha$ image.
    \end{tablenotes}
\end{threeparttable}
\end{table}

\subsection{Overall Assessment} \label{sec:assess}

Table \ref{tab:deepmag_comparison}
presents the averaged metric values 
obtained by running DeepMag on the 
371 testing samples
in the HMI 
(MDI, respectively)
era where DeepMag was trained on the 
18,978 training samples
in the HMI era 
described in Table \ref{tab:data_summary}.
For comparison purposes, Table \ref{tab:deepmag_comparison} also includes results from the two baseline methods
(DeepMag-p and DeepMag-h).
In Table \ref{tab:deepmag_comparison},
$\downarrow$ indicates that the lower values are better, while $\uparrow$ indicates that the higher values are better.
The best values are highlighted in
bold.

It can be seen from Table \ref{tab:deepmag_comparison} that, 
DeepMag consistently outperforms the two baseline methods 
(DeepMag-p and DeepMag-h) 
across all four evaluation metrics 
(MAE, SSIM, CC, and PSNR) 
for both the $B_x$ and $B_y$ components, 
regardless of whether HMI or MDI magnetograms are used as input.
Furthermore, DeepMag produces quite different metric values 
in reconstructing the $B_x$ and $B_y$ components
(e.g., in the MDI era, MAE = 69.8 G for $B_x$ versus MAE = 50.8 G for $B_y$).
In principle, from a deep learning perspective, 
comparable reconstruction performance would be expected 
for the two transverse magnetic field components 
if their statistical properties and observational conditions were equivalent. 
However, in practice, 
the two components are not statistically equivalent in our test sets. 
Since the test sets were constructed by tracking individual ARs, 
their apparent positions on the solar disk, 
as viewed from Earth, 
vary substantially in the east–west direction due to solar rotation, 
while remaining relatively stable in the north–south direction. 
Consequently, projection effects influence the statistical properties of $B_x$ and $B_y$ differently. 
This inherent difference in the test sets may explain the discrepancy in reconstruction performance between the $B_x$ and $B_y$ components.

\begin{table*}
\centering
\caption{Quantitative Comparison of the Three Studied Models}
\label{tab:deepmag_comparison}
\begin{tabular}{lcccccc}
\toprule
\textbf{Instrument} & \textbf{Component} & \textbf{Model} & \textbf{MAE (G) $\downarrow$} & \textbf{SSIM $\uparrow$}
& \textbf{CC $\uparrow$} & 
\textbf{PSNR (dB) $\uparrow$} \\
\midrule
\multirow{6}{*}{HMI}
& \multirow{3}{*}{$B_x$}
& DeepMag   & \textbf{40.3} & \textbf{0.917} & \textbf{0.902} & \textbf{39.1} \\
& & DeepMag-p & 45.0 & 0.887 & 0.833 & 38.1 \\
& & DeepMag-h & 50.7 & 0.839 & 0.728 & 37.0 \\
\cmidrule(lr){2-7}
& \multirow{3}{*}{$B_y$}
& DeepMag   & \textbf{35.1} & \textbf{0.918} & \textbf{0.893} & \textbf{40.1} \\
& & DeepMag-p & 39.8 & 0.881 & 0.798 & 38.9 \\
& & DeepMag-h & 40.5 & 0.877 & 0.745 & 38.7 \\
\midrule
\multirow{6}{*}{MDI}
& \multirow{3}{*}{$B_x$}
& DeepMag   & \textbf{69.8} & \textbf{0.789} & \textbf{0.769} & \textbf{34.3} \\
& & DeepMag-p & 76.3 & 0.748 & 0.674 & 32.9 \\
& & DeepMag-h & 79.2 & 0.700 & 0.614 & 32.2 \\
\cmidrule(lr){2-7}
& \multirow{3}{*}{$B_y$}
& DeepMag   & \textbf{50.8} & \textbf{0.827} & \textbf{0.750} & \textbf{36.3} \\
& & DeepMag-p & 54.3 & 0.756 & 0.646 & 35.9 \\
& & DeepMag-h & 56.6 & 0.751 & 0.614 & 35.24 \\
\bottomrule
\end{tabular}

\begin{threeparttable}
   \flushleft ~\textbf{Notes.}
   \begin{tablenotes}
       \small
   \item[] The evaluation is based on 371 HMI - MDI magnetogram pairs obtained during the period of overlapping operation for both HMI and MDI (April 2010 - April 2011).
   \end{tablenotes}
\end{threeparttable}
\end{table*}

The above results demonstrate the effectiveness of the proposed physics-guided loss function and the usefulness of including
the H$\alpha$ image
in the input to the DeepMag model.
Furthermore, we can see from 
Table \ref{tab:deepmag_comparison}
that
DeepMag performs better in HMI testing samples than in MDI testing samples.
This performance difference may be attributed to 
the reduced spatial information in MDI magnetograms 
compared to HMI magnetograms, 
even at the matched spatial resolution, 
as well as the fact that DeepMag was trained exclusively on HMI data.

\subsection{Case Studies on HMI Data} \label{sec:cs_hmi}

\begin{figure*}
  \centerline{
    \includegraphics[width=1.0\textwidth]{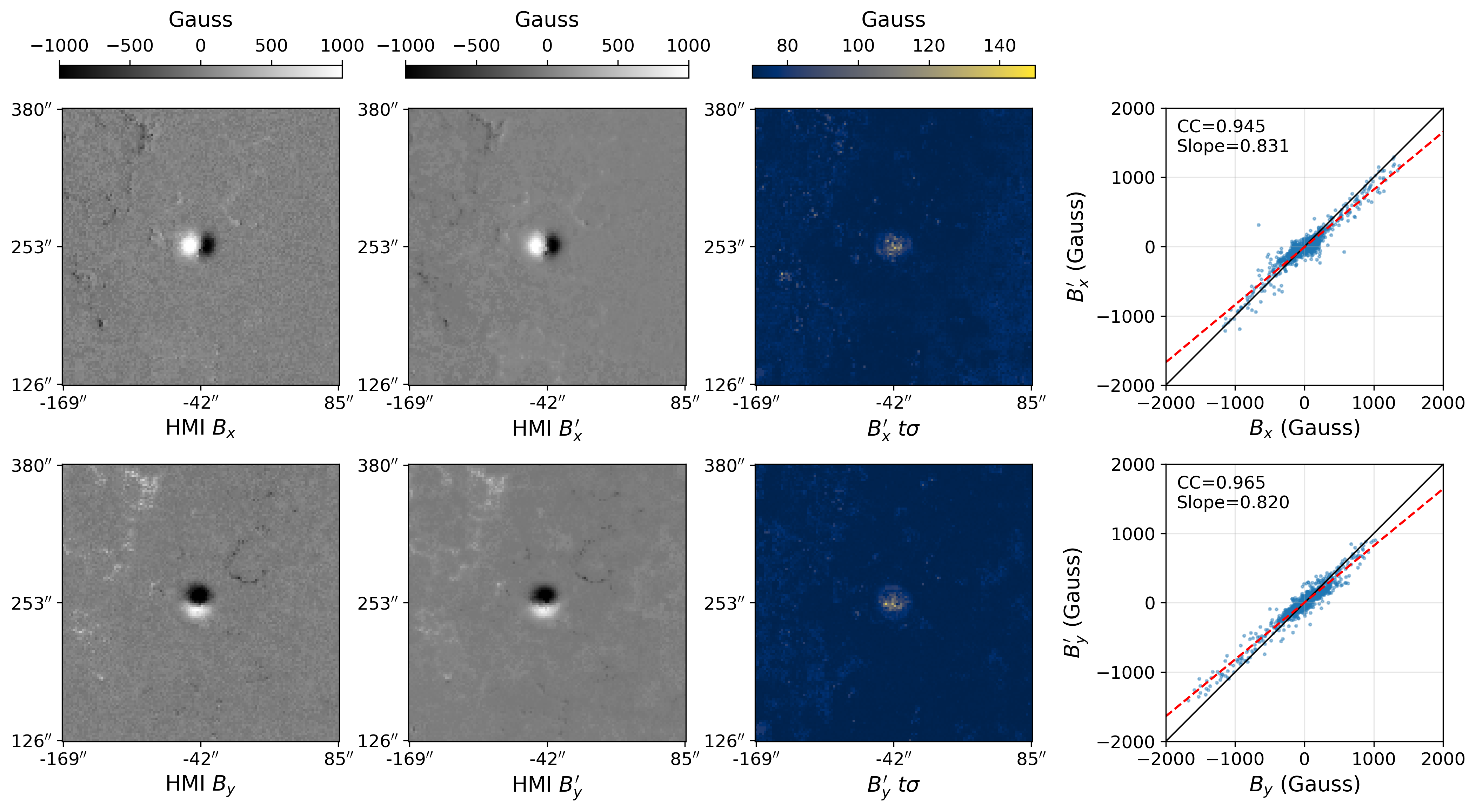}
  }
  \vspace{-0.0\textwidth}
  \caption{Comparison between the  
  true (non-primed)
  and 
  generated (primed)
  vector components
  based on the HMI testing sample from AR 14347
  collected at 09:12:00 UT on 22 January 2026. 
  The first column shows the true $B_{x}$, $B_{y}$ from HMI.
  The second column shows the 
  DeepMag-predicted 
$B_{x}^{\prime}$,
$B_{y}^{\prime}$ for HMI.
The third column shows the uncertainty maps 
  associated with the predicted 
$B_{x}^{\prime}$,
$B_{y}^{\prime}$.
The fourth column shows scatter plots.
In each scatter plot,
the black diagonal line corresponds to 
equivalence between the measured/true and predicted pixel values
while the red dashed line 
with the specified slope
shows
the least-squares linear regression fit between the true and predicted
pixel
values.
}
\label{fig:s1_hmi}
\end{figure*}

Figure \ref{fig:s1_hmi} 
compares 
the true vector field components
$B_{x}$, $B_{y}$,
shown in the first column,
with 
DeepMag-predicted 
$B_{x}^{\prime}$,
$B_{y}^{\prime}$,
shown in the second column,
on an alpha-class AR NOAA 14347 observed at 09:12:00 UT on 22 January 2026 in Solar Cycle 25 (HMI era)
as described in Table \ref{tab:data_summary}.
The third column 
of Figure \ref{fig:s1_hmi}
shows the uncertainty maps 
$t\sigma$
associated with the predicted 
$B_{x}^{\prime}$,
$B_{y}^{\prime}$
where
$t\sigma_{ij}$
represents the uncertainty value of the
pixel located at position $(i, j)$
of a map
as defined in
Equation (\ref{total_uncertainty}).
The fourth column 
shows 
the scatter-plot 
between true pixel values and predicted pixel values.
Areas with strong horizontal magnetic field gradients (sign changes)
have larger uncertainties.
Considering the intrinsic uncertainties in HMI measurements, 
it is more meaningful to analyze 
the magnetic-field distribution in 
strong-field areas. 
Therefore, only pixels in the HMI data 
having a total magnetic field strength  
greater than or equal to 150 G are included in the scatter plots. 
The black diagonal line in each scatter plot corresponds to pixels whose true values are identical to DeepMag-predicted values.
It is evident that, 
for both $B_{x}$ and $B_{y}$, 
the DeepMag predictions agree closely with the HMI measurements, resulting in high CC values.

\begin{figure*}[t]
  \centerline{
    \includegraphics[width=1.0\textwidth]{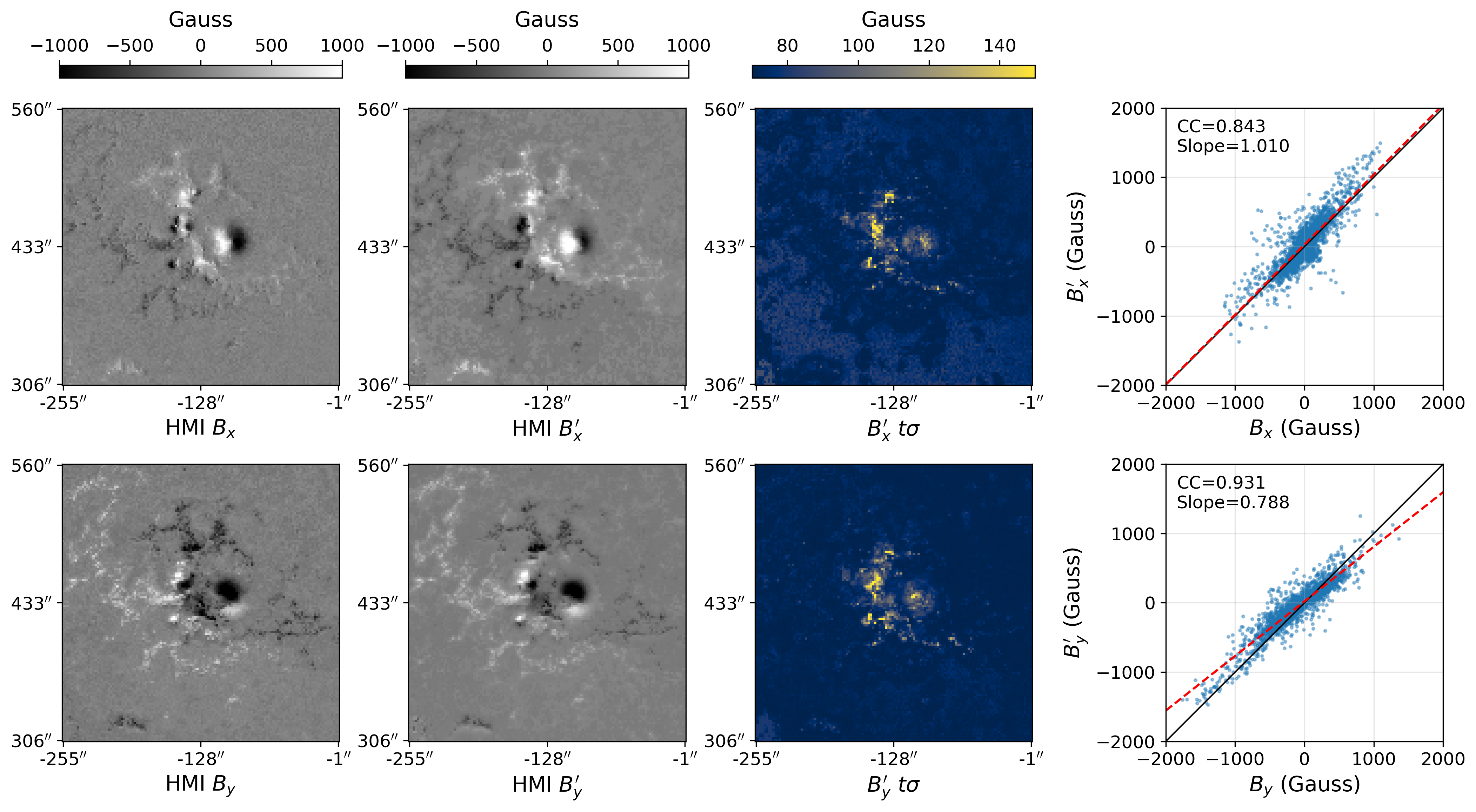}
  }
  \vspace{-0.0\textwidth}
  \caption{
    Same as Figure \ref{fig:s1_hmi}, but for AR 14324 observed at 08:00:00 UT on 1 January 2026.
}
\label{fig:s2_hmi}
\end{figure*}

Figure \ref{fig:s2_hmi} 
compares 
the true 
vector field components
$B_{x}$, $B_{y}$,
shown in the first column,
with 
DeepMag-predicted 
$B_{x}^{\prime}$,
$B_{y}^{\prime}$,
shown in the second column,
on a beta-class AR NOAA 14324 observed at 08:00:00 UT on 1 January 2026 in Solar Cycle 25 (HMI era)
as described in Table \ref{tab:data_summary}.
It can be seen in Figure \ref{fig:s2_hmi} that,
the number of sign-change areas increases, 
accompanied by more pronounced magnetic field gradients, 
leading to elevated uncertainty levels.
The scatter plots show close agreement between
the predictions generated by DeepMag and the true pixel values (i.e., the HMI measurements),
although the CC values are not as high as those
of the simpler AR shown in
Figure \ref{fig:s1_hmi}.

\subsection{Case Studies on MDI Data}

MDI magnetograms were 
initially about 1.4 times stronger than HMI magnetograms
in terms of magnetic-field strengths
\citep{2012SoPh..279..295L}, 
although this factor is now close to 1
(approximately 1.1) 
in current data 
downloaded from JSOC
\citep{2024SoPh..299...36X}.
As mentioned earlier, we adopt
the Helioprojective Cartesian (HPC) coordinate system, 
in which $B_z$ represents the LOS magnetogram.
After training our DeepMag model 
using the 18,978 training samples in the HMI era described in Table \ref{tab:data_summary}, 
we use the trained model to reconstruct
synthetic transverse field components 
$B_x^{\prime}$, $B_y^{\prime}$ 
for an input MDI LOS magnetogram, $B_{LOS}$. 
Next, we 
compare the 
synthetic MDI images
with the corresponding 
ground-truth HMI images.
The 
synthetic MDI images 
and the corresponding true/observed HMI images are comparable 
in terms of scaling factor, spatial resolution, and coordinate system.
It should be pointed out that 
although the MDI-to-HMI scaling factor is approximately 1.1 on average
as indicated above, 
model limitations yield an average scaling factor of 0.94 
for the reconstructed $B_x^{\prime}$ and $B_y^{\prime}$ 
relative to the corresponding true/observed HMI data.

\begin{figure*}
  \centerline{
    \includegraphics[width=1.0\textwidth]{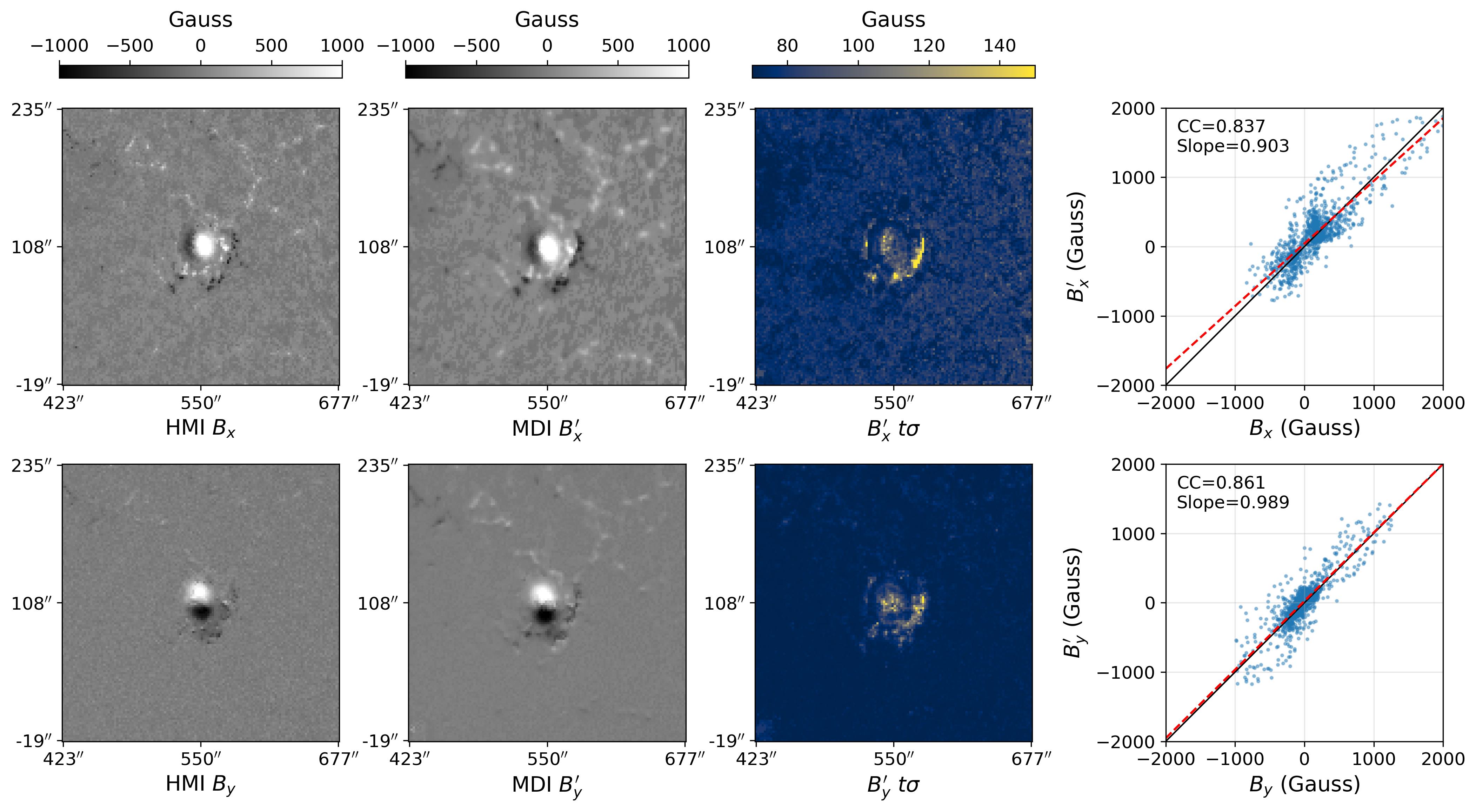}
  }
  \vspace{-0.0\textwidth}
  \caption{
  Comparison between the 
  true (non-primed)
  and  
  generated (primed)
  vector components
  based on the MDI testing sample 
  from AR 11101
  collected at 09:36:00 UT on 2 September 2010.
   The first column shows the true $B_{x}$, $B_{y}$ from HMI.
  The second column shows the
  DeepMag-predicted 
$B_{x}^{\prime}$,
$B_{y}^{\prime}$ for MDI.
The third column shows the uncertainty maps 
  associated with the predicted 
$B_{x}^{\prime}$,
$B_{y}^{\prime}$.
The fourth column shows scatter plots.
Model limitations yield scaling factors of 0.903 and 0.989,
respectively,
for the predicted $B_x^{\prime}$ and $B_y^{\prime}$ relative to
the true $B_{x}$, $B_{y}$ from HMI.
}
\label{fig:s1}
\end{figure*}

\begin{figure*}
  \centerline{
    \includegraphics[width=1.0\textwidth]{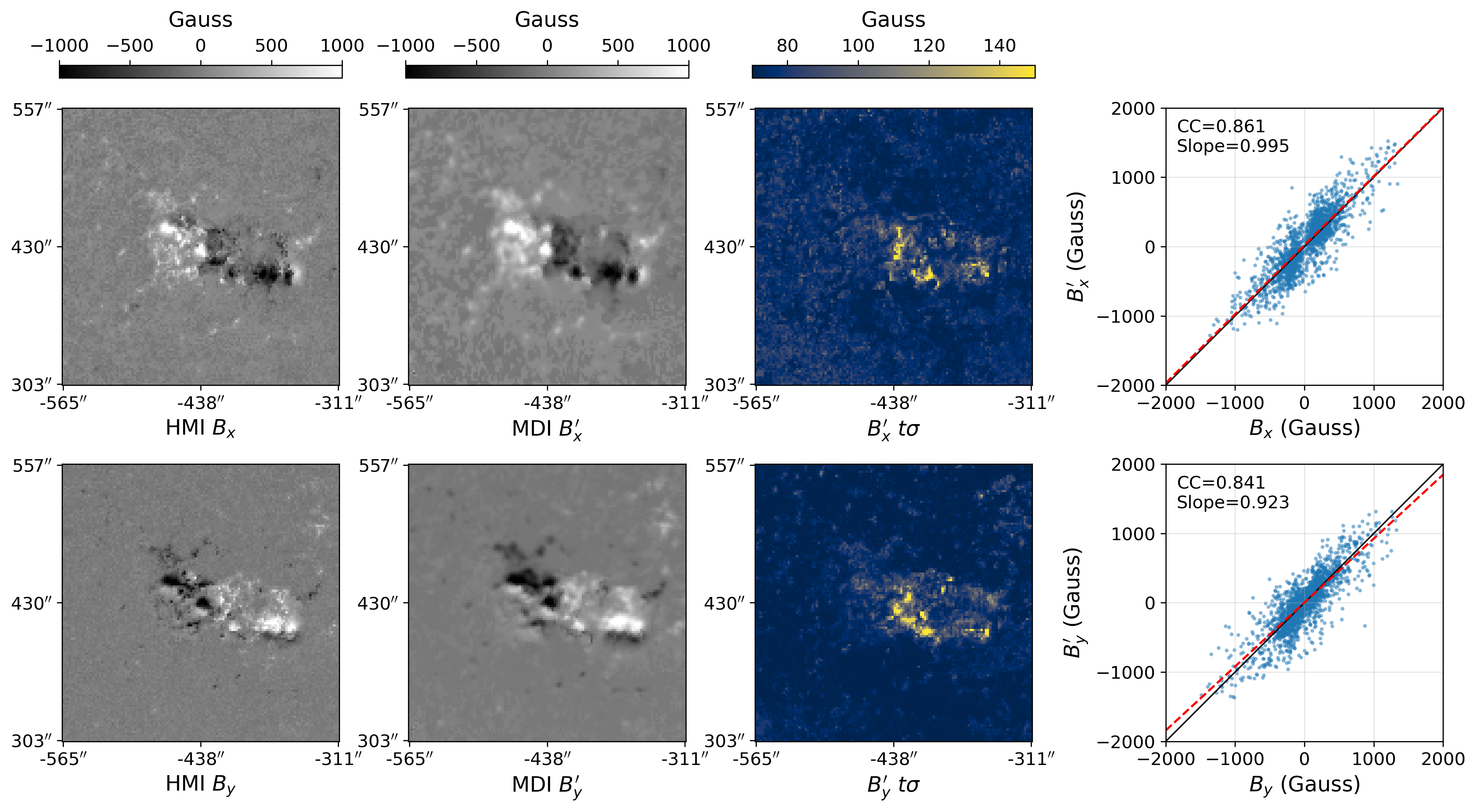}
  }
  \vspace{-0.0\textwidth}
  \caption{
    Same as Figure \ref{fig:s1}, but for AR 11169 observed at 09:36:00 UT on 9 March 2011.
}
\label{fig:s2}
\end{figure*}

Figure \ref{fig:s1} 
compares 
the true 
vector field components
$B_{x}$, $B_{y}$,
shown in the first column,
with 
DeepMag-predicted 
$B_{x}^{\prime}$,
$B_{y}^{\prime}$,
shown in the second column,
on an alpha-class AR NOAA 11101 observed at 09:36:00 UT on 2 September 2010 in Solar Cycle 24 (MDI era)
 as described in Table \ref{tab:data_summary}.
It can be seen in Figure \ref{fig:s1} that,
for both $B_{x}$ and $B_{y}$,
the predictions for MDI 
are close to the corresponding HMI measurements.
Notably, in the MDI predictions, 
areas with sign changes exhibit higher uncertainty levels.
Although the points in the scatter plots here
appear more dispersed than those in Figure \ref{fig:s1_hmi},
the overall distribution of the points is similar to that in Figure \ref{fig:s1_hmi},
with reasonably good CC values.

Figure \ref{fig:s2} 
compares 
the true 
vector field components
$B_{x}$, $B_{y}$,
shown in the first column,
with 
DeepMag-predicted 
$B_{x}^{\prime}$,
$B_{y}^{\prime}$,
shown in the second column,
on a beta-class AR NOAA 11169 observed at 09:36:00 UT on 9 March 2011 in Solar Cycle 24 (MDI era)
 as described in Table \ref{tab:data_summary}.
It can be seen in Figure \ref{fig:s2} that, 
despite being evaluated 
in a cross-instrument setting
in a more complex AR,
DeepMag still shows good performance. 
The reconstructed MDI vector magnetograms appear to be highly consistent with the corresponding HMI observations.
The scatter plots confirm that 
the predictions generated by DeepMag closely follow the distribution of the HMI measurements, 
with CC values near 0.85. 

\section{Generalizability of DeepMag}
\label{sec:cs}

To understand whether DeepMag works with 
out-of-distribution data,
we conducted more experiments using
additional data sources, including 
the Mees Solar Observatory \citep{1996SoPh..168..229M}, 
the Big Bear Solar Observatory (BBSO),
and the Global Oscillation Network Group (GONG; \citealt{1996Sci...272.1284H, 2026SoPh..301...50J}).
The data in these additional sources
are different from the 
HMI and KSO data used for DeepMag training
 (see Table \ref{tab:data_summary}).
Due to the lack of information on
the input uncertainty, the DeepMag uncertainty estimation component was turned off here.
We collected AR images
from the Mees Solar Observatory, 
available in 
the Community Online Resource for Advanced Data Analysis (CORA) archive 
maintained by Northwest Research Associates (NWRA).\footnote{\url{https://www.cora.nwra.com/}}
In addition, we collected full-disk images
from the 
BBSO full-disk H$\alpha$ website\footnote{\url{https://www.bbso.njit.edu/Research/FDHA/}}
and the GONG data archive.\footnote{\url{https://gong.nso.edu/}}
From the AR and full-disk images collected, 
we cropped and obtained samples
using the same procedure as described 
in Section \ref{sec:data}.

\subsection{Results on Mees Data}

\begin{figure*}
  \centerline{
    \includegraphics[width=0.85\textwidth]{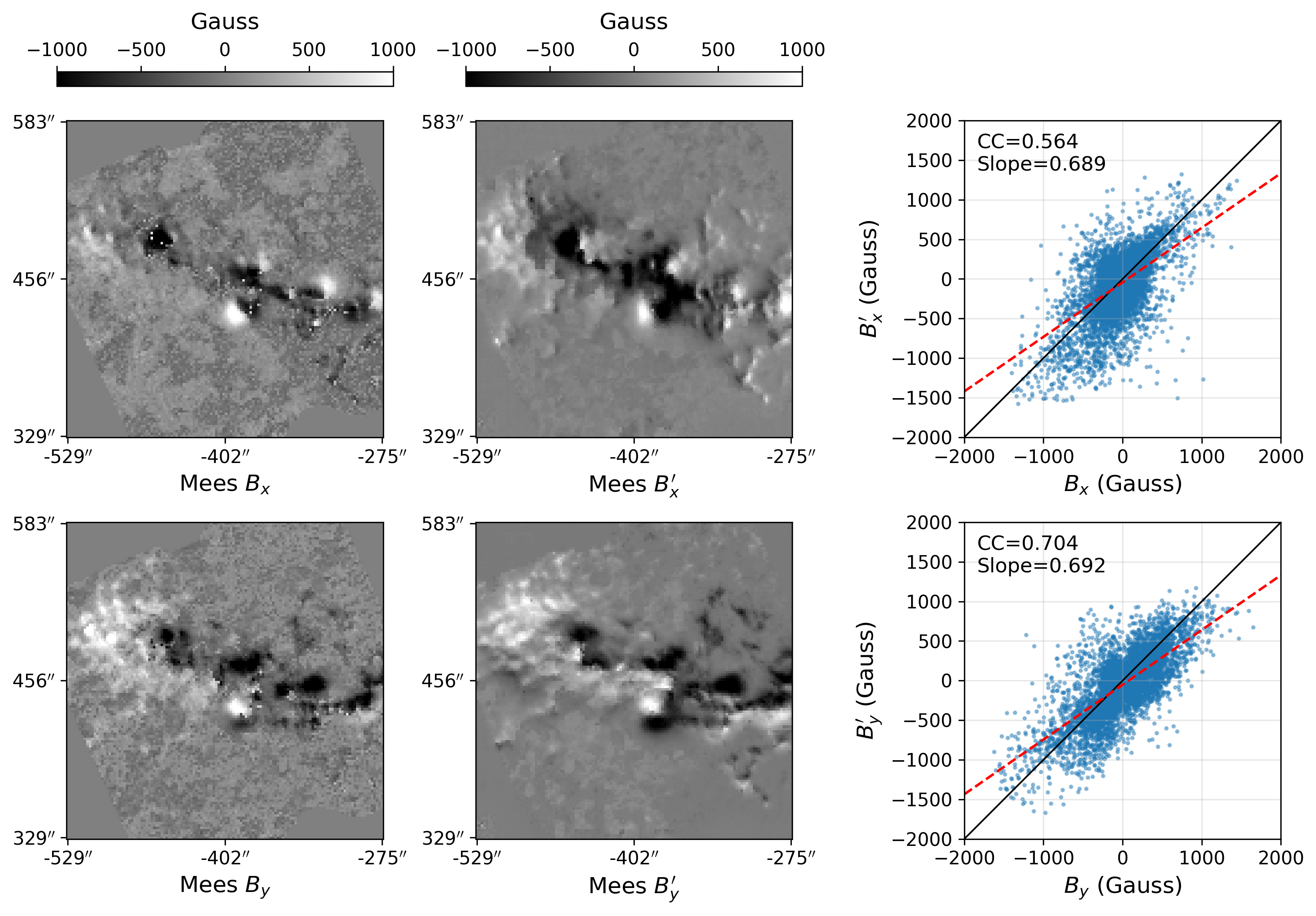}
  }
  \vspace{-0.0\textwidth}
  \caption{
  Comparison between the 
  true (non-primed)
  and 
  generated (primed) 
  vector components
  based on the Mees testing sample 
  from AR 09445
  collected at 16:00:00 UT on 2 May 2001.
   The first column shows the true $B_{x}$, $B_{y}$ from Mees.
  The second column shows the DeepMag-predicted 
$B_{x}^{\prime}$,
$B_{y}^{\prime}$ for Mees.
The third column shows scatter plots.
  }
\label{fig:mees_m}
\end{figure*}

Here, the input to the 
trained DeepMag model contains 
a $B_z$ magnetogram of Mees and an H$\alpha$ image of BBSO,
and the ground-truth label includes
the corresponding $B_x$ and $B_y$ magnetograms of Mees.
Figure \ref{fig:mees_m} 
compares 
the true vector field components
$B_{x}$, $B_{y}$,
shown in the first column,
with 
DeepMag-predicted 
$B_{x}^{\prime}$,
$B_{y}^{\prime}$,
shown in the second column,
on a beta-class AR NOAA 09445 observed at 16:00:00 UT on 2 May 2001 in Solar Cycle 23.
The third column 
of Figure \ref{fig:mees_m}
shows 
the scatter plots 
between the true pixel values and the predicted pixel values, 
where only pixels 
having a total magnetic field strength  
greater than or equal to 150 G are considered.
It can be seen from Figure \ref{fig:mees_m} that 
although the Mees testing data have a different distribution than the HMI and KSO data used to train the DeepMag model,
the model works reasonably well in the Mees testing data,
with CC values greater than 0.60.
\subsection{Results on GONG Data}

\begin{figure*}
  \centerline{
    \includegraphics[width=0.85\textwidth]{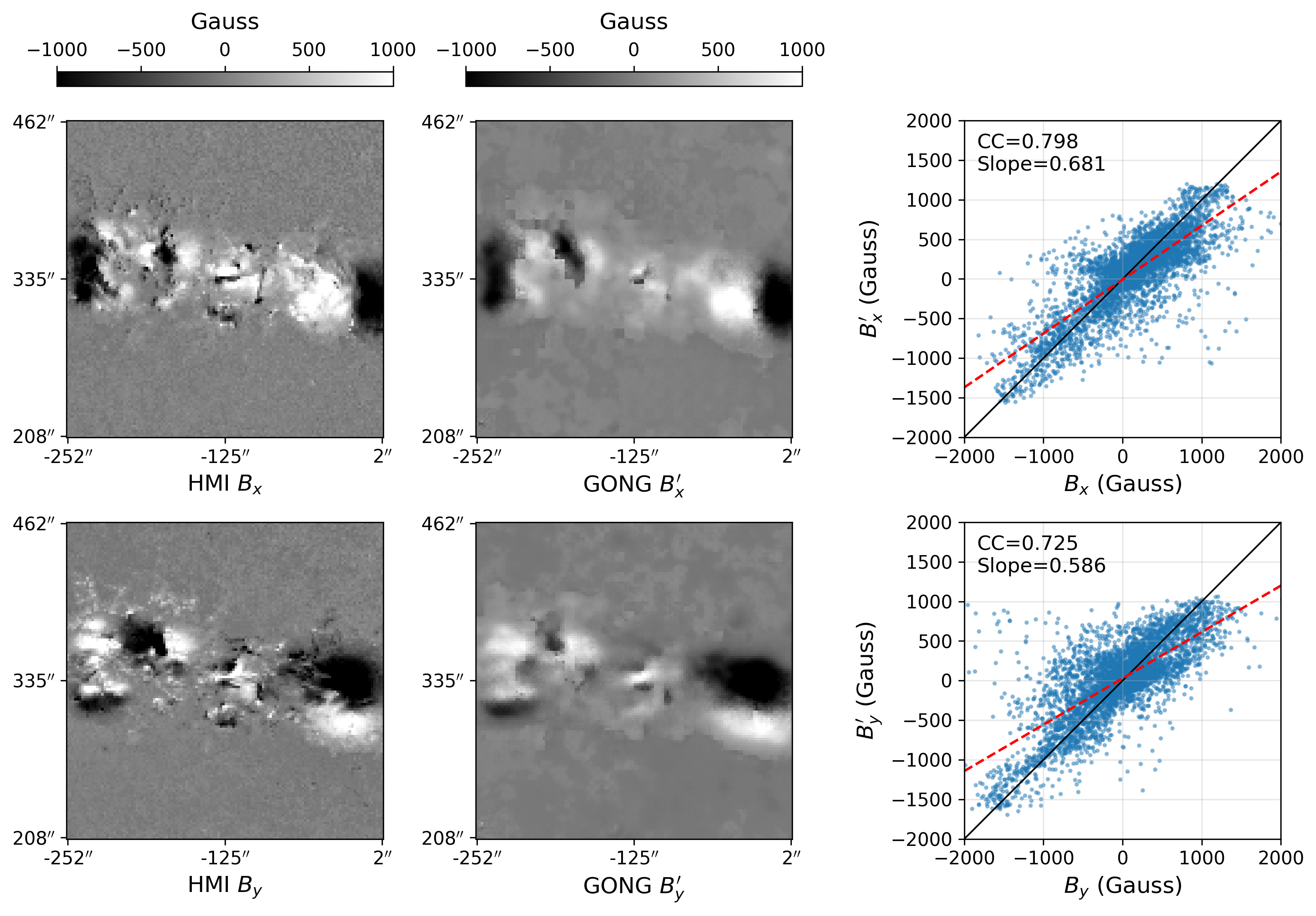}
  }
  \vspace{-0.0\textwidth}
  \caption{
  Comparison between the 
  true (non-primed)
  and 
  generated (primed) 
  vector components
  based on the GONG testing sample 
  from AR 14366
  collected at 00:00:00 UT on 4 February 2026.
   The first column shows the true $B_{x}$, $B_{y}$ from HMI.
  The second column shows the DeepMag-predicted 
$B_{x}^{\prime}$,
$B_{y}^{\prime}$ for GONG.
The third column shows scatter plots.
  }
\label{fig:gong}
\end{figure*}

Here, the input to the trained DeepMag model contains 
a LOS magnetogram and an H$\alpha$ image of GONG,
and the label includes
the corresponding $B_x$ and $B_y$ magnetograms of HMI.
Figure \ref{fig:gong} 
compares 
the true vector field components
$B_{x}$, $B_{y}$,
shown in the first column,
with 
DeepMag-predicted 
$B_{x}^{\prime}$,
$B_{y}^{\prime}$,
shown in the second column,
on a beta-class AR NOAA 14366 observed at 00:00:00 UT on 4 February 2026 in Solar Cycle 25. 
The scatter plots 
in Figure \ref{fig:gong} 
show that DeepMag
works reasonably well on 
the GONG data,
with CC values greater than 0.70.
These results indicate that 
the DeepMag model trained by HMI and KSO data can work on
out-of-distribution testing data
such as those from Mees, BBSO and GONG.

\section{Physics-based Analysis of Model Predictions} \label{sec:p_val}

We further pursued physics-based analysis of model
predictions
by conducting two additional experiments:
(1)
to compare physical parameters,
including
the total unsigned current helicity and 
the mean gradient of the horizontal magnetic field, 
calculated from generated
MDI vector components with those
calculated from corresponding true HMI vector components;
(2) 
to compare the nonlinear force-free field (NLFFF) extrapolation result
obtained by
generated
MDI vector components
with
that obtained by 
corresponding true HMI vector components
where a vector magnetogram, true or generated,
was used as a boundary condition for NLFFF
extrapolation.
The experiments were carried 
out on the data in the overlap period between
April 2010 and April 2011, in which
both MDI and HMI data were available.
Because physical parameter calculation and NLFFF extrapolation require fixed pixel values,
the uncertainty estimation component of DeepMag
was turned off in these experiments.
As mentioned above, all experiments were performed using the MDI spatial resolution.

\subsection{Analysis with 
Physical Parameter Calculation}

We first built a sequence of 33 MDI LOS magnetograms and corresponding GONG  
H$\alpha$ images 
from 17:36:00 UT on 12 February 2011 to 22:24:00 UT on 15 February 2011
in a selected AR NOAA 11158.
We then sent each pair of aligned MDI LOS magnetogram
and 
GONG
H$\alpha$ image 
to the trained DeepMag model
to obtain synthetic
MDI  
$B_{x}^{\prime}$,
$B_{y}^{\prime}$
magnetograms.
Next, we used the 
algorithm described in
\citet{2023ApJS..265...28J}
to locate the polarity inversion lines (PILs) 
in the MDI LOS magnetograms.
Finally, using the 
sequence of MDI LOS magnetograms 
and synthetic 
$B_{x}^{\prime}$,
$B_{y}^{\prime}$
magnetograms,
we calculated the physical parameters, including 
the total unsigned current helicity and 
the mean gradient of the horizontal magnetic field,
in the PIL regions
based on the 
formulas described in
\citet{2014SoPh..289.3549B}.
Similarly, we calculated the two physical parameters using the corresponding sequence of HMI vector magnetograms. 
These physical parameters 
have been shown to contribute significantly to 
solar eruption predictions
\citep{2015ApJ...798..135B, 2022ApJS..263...28Z, 2023A&A...674A.159D, 2025ApJ...981...37Z}.

\begin{figure*}
  \centerline{
    \includegraphics[width=0.85\textwidth]{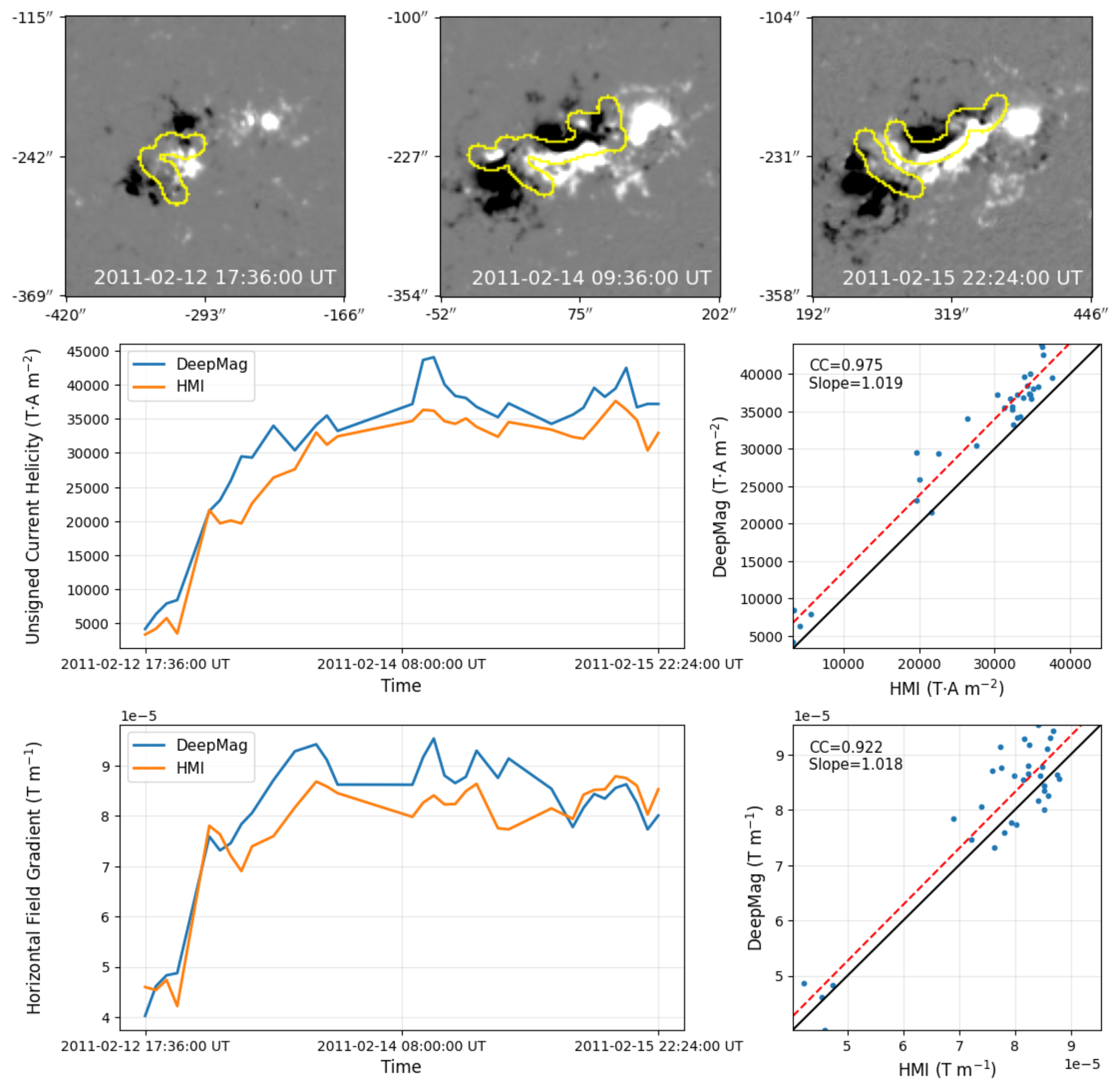}
  }
  \vspace{-0.0\textwidth}
  \caption{Comparison of the total unsigned current helicity
  and the mean gradient of the horizontal magnetic field,  
 calculated by a sequence of 33 
 DeepMag-generated
 synthetic MDI vector magnetograms and
 the corresponding true HMI vector magnetograms respectively,
  in AR 11158 
 from 17:36:00 UT on 12 February 2011 to 22:24:00 UT on 15 February 2011. 
  Top: three 
  representative
  MDI LOS magnetograms,
  used by DeepMag to generate the synthetic MDI vector magnetograms,
  with highlighted PIL regions in which the physical parameters are calculated.
  Middle: 
  curves showing
  the calculated total unsigned current helicity values and their scatter plot.
  Bottom: 
  curves showing
  the calculated mean gradient values of the horizontal magnetic field
  and their scatter plot.}
\label{fig:hc_hg_mdi}
\end{figure*}

Figure \ref{fig:hc_hg_mdi} presents the results.
From top to bottom, 
the first row shows the MDI LOS magnetograms of AR 11158 
at the beginning, middle, and end of the
sequence of 33 magnetograms.
The areas enclosed by the yellow contours indicate the PIL regions 
used to calculate the physical parameters.
The second 
(third, respectively)
row compares the total unsigned current helicity
(the mean gradient of the horizontal magnetic field, respectively)
values calculated by the synthetic MDI vector magnetograms with
those calculated by the corresponding true HMI vector magnetograms. 
It can be seen in 
Figure \ref{fig:hc_hg_mdi} that
the temporal evolution trends of the
physical parameters are consistent 
for the synthetic MDI vector 
magnetograms and true HMI vector 
magnetograms, with CC values 
greater than 0.90,
suggesting
that DeepMag has learned 
important physical characteristics 
of the real magnetic field.

\subsection{Analysis with Nonlinear Force-free Field Extrapolation}

\begin{figure*}
  \centerline{
    \includegraphics[width=0.8\textwidth]{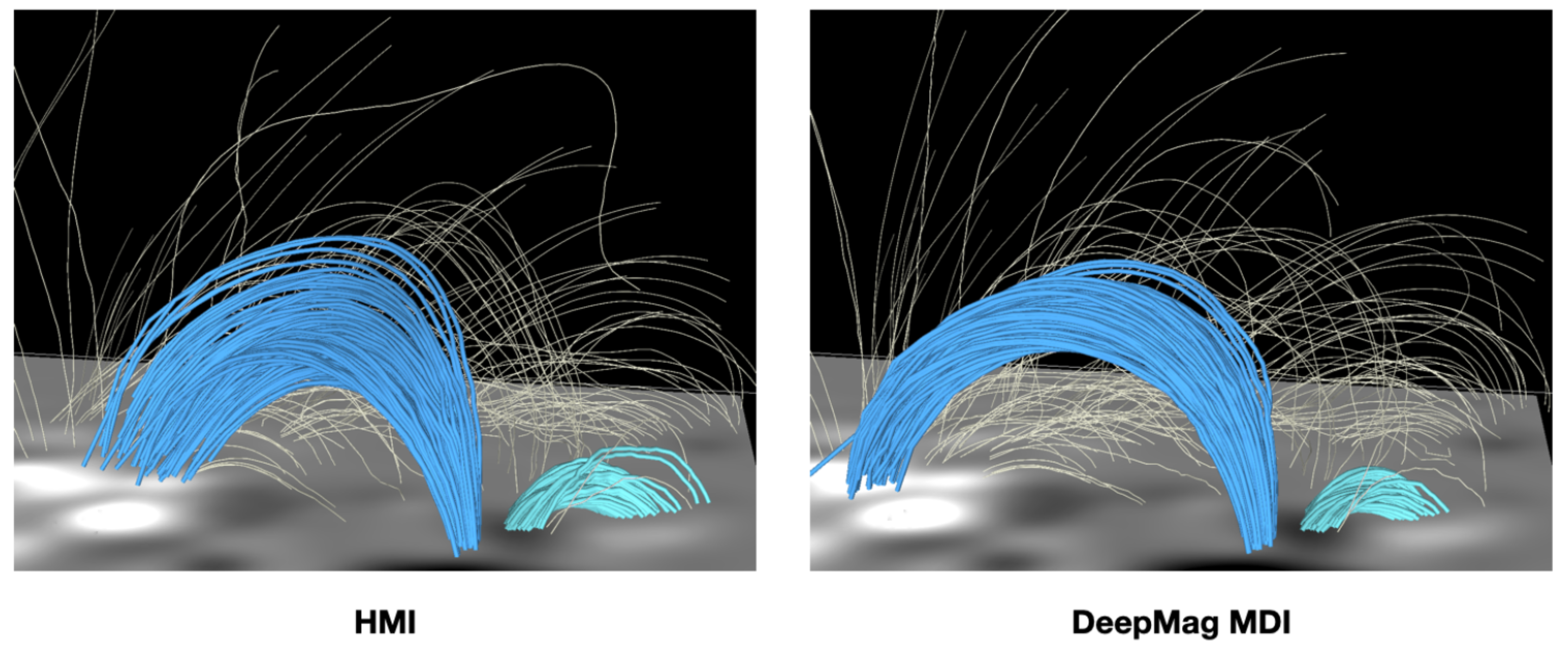}
  }
  \vspace{-0.0\textwidth}
  \caption{3D visualizations of the NLFFF results of AR 11169 at 09:36:00 UT on 9 March 2011.
  Left: visualization of the NLFFF extrapolation result 
  derived from the HMI data.
  Right: visualization of the NLFFF extrapolation result 
  derived from the 
  DeepMag-generated 
  MDI 
  data. 
  The 
  dark blue and light blue 
  structures in the figure represent two magnetic flux structures located within the same region.}
\label{fig:s1_flow}
\end{figure*}

\begin{figure*}
  \centerline{
    \includegraphics[width=0.9\textwidth]{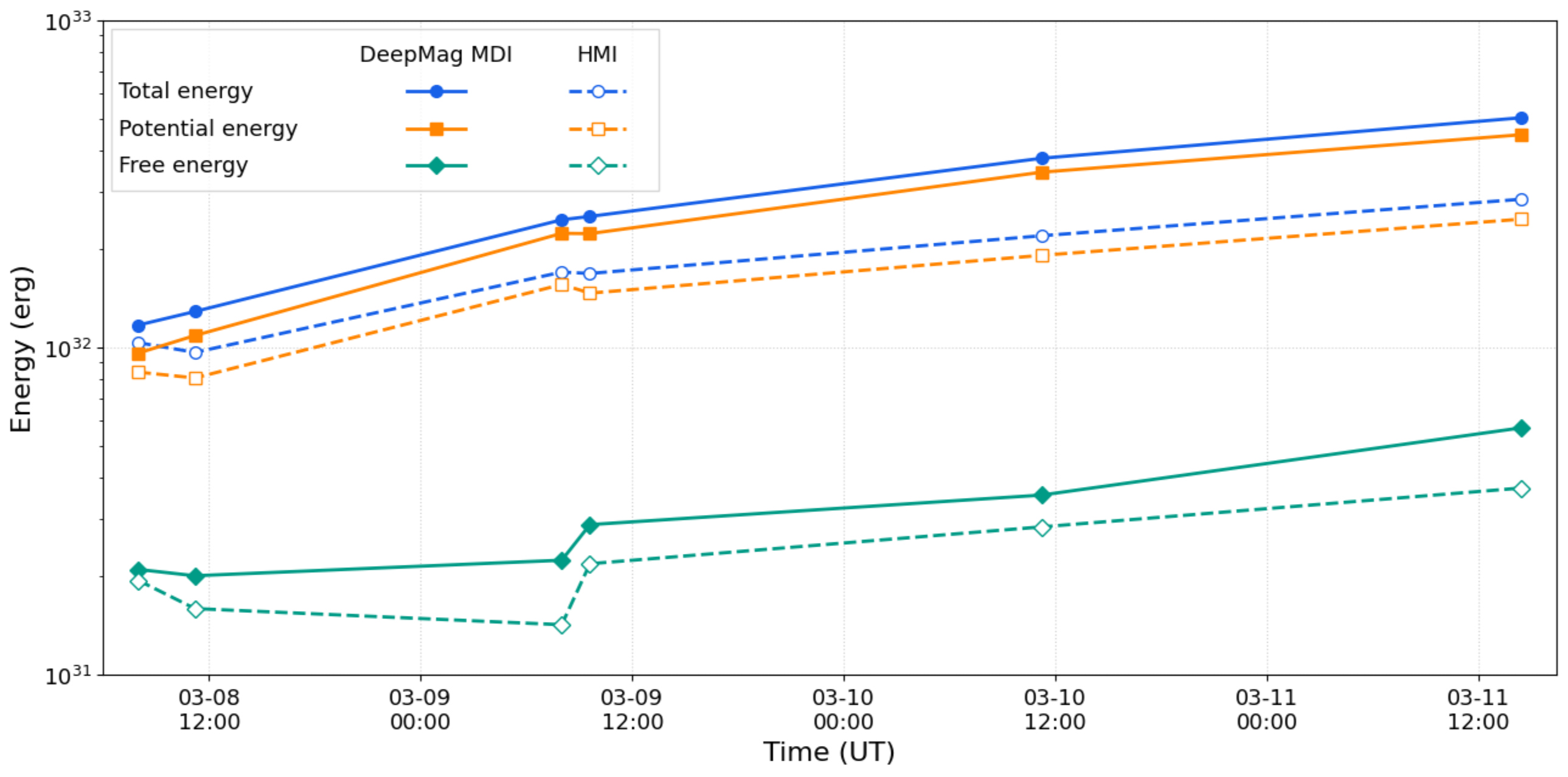}
  }
  \vspace{-0.0\textwidth}
  \caption{
  Temporal evolution of the total, potential, and free magnetic energies 
  derived from the NLFFF extrapolations of 
  a sequence of 6
 DeepMag-generated
 synthetic MDI vector magnetograms and
 the corresponding true HMI vector magnetograms respectively
  in AR 11169 
  from 08:00:00 UT on 8 March 2011 
  to 14:24:00 UT on 11 March 2011. 
  Solid lines represent the results derived from the DeepMag-generated MDI
  vector
  data, 
  while dashed lines represent those derived from the corresponding true HMI vector data. 
  }
\label{fig:nlfff_para}
\end{figure*}

Here, we selected an MDI LOS magnetogram
from AR NOAA 11169 at 09:36:00 UT on 9 March 2011.
Then, we sent the MDI LOS magnetogram and its corresponding 
KSO 
H$\alpha$ image
to the trained DeepMag model
to obtain synthetic
MDI components 
$B_{x}^{\prime}$,
$B_{y}^{\prime}$.
Next, a preprocessing procedure was applied 
to the synthetic MDI vector magnetogram
\citep{2006SoPh..233..215W}
and the preprocessed result was used
as a boundary condition 
for the NLFFF extrapolation
algorithm
\citep{2004SoPh..219...87W}. 
Similarly, 
we obtained the NLFFF result for 
the corresponding HMI vector magnetogram. 
Figure \ref{fig:s1_flow}
presents the results.
The 3D magnetic field configuration reconstructed from 
the DeepMag-generated MDI data 
reproduces the geometry of the selected field region, 
as indicated by the consistent trajectories of the 
dark blue and light blue 
field lines. 
In addition, the overall magnetic connectivity traced by the yellow field lines
in the MDI result
shows a structural similarity to that in the HMI result.
The 
CC
between the MDI result and the HMI result is approximately
0.95,
indicating that the DeepMag model effectively captures 
the spatial structural information of the magnetic field 
when generating 
$B_{x}^{\prime}$ and
$B_{y}^{\prime}$
components.

Furthermore, we calculated the total, potential and free magnetic energies 
from the NLFFF results over 
a sequence of 6 DeepMag-generated synthetic MDI vector magnetograms
and the corresponding true HMI vector magnetograms, respectively,
in AR 11169
from 08:00:00 UT on 8 March 2011 to 14:24:00 UT on 11 March 2011.
Figure \ref{fig:nlfff_para} 
presents the results.
The three magnetic energies
calculated by the 
DeepMag-generated MDI vector magnetograms 
exhibit a similar temporal trend 
as those calculated by the
corresponding true HMI vector magnetograms 
with a CC of 0.996, 0.992, and 0.962 for 
total, potential, and free magnetic energy, respectively.
DeepMag-generated MDI vector magnetograms systematically show 
both higher potential energy 
and free magnetic energy (i.e., non-potentiality) 
compared to the ground truth. 
However, given the close correspondence between the two, 
our results further demonstrate
the usability of DeepMag-generated MDI vector magnetograms.

\section{Discussion} \label{sec:dis}

It is noted that
the DeepMag model provides smoother (see, for example, Figure \ref{fig:s1}) but slightly 
more energy-massive magnetograms (see Figure \ref{fig:nlfff_para})
than the ground truth. 
The smoothness may be due to both algorithmic and physical reasons: 
we use the AdamW optimizer that performs local-scale averaging in model optimization, 
and at the same time, we use chromospheric H$\alpha$ maps 
to constrain our magnetic field 
prediction,
where chromospheric fields are expected to be smoother 
(more expanded) 
than photospheric ones, 
especially in strong-field regions.

Our evaluations have been performed considering vector components
$B_{x}$ and
$B_{y}$
individually and separately.
In additional experiments,
we calculated 
the vector correlation metric, denoted $C_{\mathrm{vec}}$,
to evaluate the overall agreement 
between the reconstructed 
and ground-truth vector magnetograms 
\citep{2008SoPh..247..269M}. 
In general, $C_{\mathrm{vec}}$ measures the agreement between two 
full magnetic field vectors, 
accounting for 
both 
relative field strengths and the directions. 
The value of $C_{\mathrm{vec}}$ ranges from $-1$ to $1$, 
with a value of $1$ indicating perfect correlation.
To construct full magnetic field vectors for evaluation, 
we combine 
the predicted $B_x$ and $B_y$ components with the HMI $B_z$ component and the MDI LOS magnetogram 
for the HMI and MDI test sets, respectively. 
For the HMI test set, 
The $C_{\mathrm{vec}}$ value for DeepMag is 
0.945,
compared to 0.902 
for DeepMag-p 
and 0.839 
for DeepMag-h. 
For the MDI test set, 
the $C_{\mathrm{vec}}$ value for DeepMag is
0.801, 
compared to
0.724  
for DeepMag-p 
and 0.696  
for DeepMag-h. 
DeepMag consistently outperforms 
the two baseline methods 
in terms of overall vector-field agreement  
across the two test sets.

Previously, 
\citet{2023SoPh..298...87J}
used a different model and dataset to
reconstruct vector magnetograms for SOHO/MDI.
DeepMag differs from the previous model in three ways.
First, the previous model reconstructs 
$B_x$, $B_y$ directly.
In contrast, 
DeepMag reconstructs
the magnetic field strength ($B$), inclination ($\theta$), and azimuth ($\phi$), which are then
converted to $B_x$, $B_y$, $B_z$.
Second, the previous model 
employs a pixel-wise MAE loss, 
while DeepMag adopts a physics-guided loss function 
that incorporates physically meaningful 
information into model optimization.
Third, the previous model outputs
fixed pixel values, while 
DeepMag provides uncertainty estimates on the 
predicted pixel values.
The previous model achieved 
slightly lower performance
on the MDI test set with 
MAE $\approx$ 90 G, 
compared to 
MAE $\approx$ 60 G 
obtained by DeepMag,
although a direct comparison between our work and 
the previous work is not possible because the
models, algorithms and datasets used by the two works differ.

It should be pointed out that
DeepMag works on ARs 
within $45^\circ$ of the solar disk center to 
avoid severe
projection effects.
Thus, the massive transformation of 
the MDI data into vector fields will give credible results only up to 
$45^\circ$ 
from the central meridian. 
Any data generated beyond this range would have to be ignored.
Another limitation is that 
DeepMag works at the spatial resolution of MDI data.
Increasing the spatial 
resolution
from that of MDI ($\sim 2\arcsec$/pixel) 
to that of HMI ($\sim 0.5\arcsec$/pixel) 
would theoretically increase the intermediate feature-map memory requirements by a factor of 16, 
with a comparable increase in training time expected 
under similar computational conditions.
Future work includes extending the model
to work with data having higher spatial resolution
and with a broader range of AR positions
on the solar disk.

\section{Conclusion} \label{sec:con}

We developed   
a deep learning model
(DeepMag) to reconstruct 
the transverse magnetic field components 
$B_{x}$, $B_{y}$ of the vector magnetograms 
of solar ARs
in the Helioprojective Cartesian (HPC) coordinate system
by jointly exploiting information from
HMI $B_{z}$ magnetograms and KSO H$\alpha$ observations.
The trained model 
was tested on
MDI LOS magnetograms.
To encourage our model to extract physically meaningful information 
from the plasma structures observed in H$\alpha$, 
we designed a 
neural network architecture dedicated to vector magnetic field reconstruction and
adopted a physics-guided loss function 
for model training.
When applying the trained model to the test data,
DeepMag achieved satisfactory performance,
better than two baseline methods.

To assess the generalizability of DeepMag 
across different solar cycles and 
different observational instruments,
we conducted experiments on 
additional datasets containing
the Mees, GONG, and BBSO observations. 
Our experimental results showed that DeepMag maintains stable performance 
across multiple solar cycles (23, 24, 25) and
multiple observational instruments, 
demonstrating good 
cross–cycle cross-instrument generalization capability.
In addition, we performed physics-based analysis 
of model predictions by comparing
the physical parameter values and the NLFFF results
obtained from the DeepMag-generated MDI vector data and
the corresponding HMI vector data.
Our analysis showed that 
the DeepMag-generated MDI vector data
is close to
the HMI vector data, 
suggesting that the reconstructed vector magnetograms 
retain physically meaningful magnetic characteristics.

On the basis of our experimental results
reported here,
we conclude that DeepMag is
a feasible tool for reconstructing
photospheric vector magnetograms of solar active regions
for SOHO and other observatories.
With an enlarged dataset that contains 
photospheric vector magnetograms
across three solar cycles (23, 24, 25),
existing tools built solely using SDO/HMI vector magnetograms could be extended based on the enlarged dataset with improved accuracy.

\begin{acknowledgments}
This work used 
magnetic field data from 
the Solar Dynamics Observatory/Helioseismic and Magnetic Imager 
\citep[SDO/HMI;][]{SDO, HMI} and
the Solar and Heliospheric Observatory/Michelson Doppler Imager 
\citep[SOHO/MDI;][]{SOHO, MDI},
as well as H$\alpha$ observations from the Kanzelhöhe Solar Observatory
\citep[KSO;][]{2021SoPh..296..164P},
for model training and testing.
The SDO/HMI and SOHO/MDI data were provided by 
the Joint Science Operations Center (JSOC) at
Stanford University, 
and the H$\alpha$ 
observations were provided by 
the KSO at the University of Graz, Austria.
SDO is a mission of NASA's Living With a Star Program, 
and SOHO is a project of international cooperation between ESA and NASA. 
In addition, the work used 
line-of-sight magnetic field data and H$\alpha$ observations 
acquired by the Global Oscillation Network Group 
\citep[GONG;][]{1996Sci...272.1284H, 2026SoPh..301...50J}
instruments operated by NISP/NSO/AURA/NSF with contribution from NOAA,  
vector magnetic field observations from 
the Mees Solar Observatory, 
available in the
NWRA Imaging Vector Magnetograph (IVM) Data Archive, 
made possible through 
the NASA/Heliophysics Data Environment Enhancements 
Program 
\citep{1996SoPh..168..229M}, 
and full-disk H$\alpha$ observations from the Big Bear Solar Observatory (BBSO). 
BBSO operation is supported by 
U.S. NSF grant AGS-2309939 and the New Jersey Institute of Technology (NJIT).
The proposed DeepMag model was 
implemented in PyTorch, NumPy and Astropy packages.
Experiments were performed on the 
Wulver high-performance computing
cluster provided by NJIT.
The study is 
partially
supported by
U.S. NSF grants 
AGS-2228996,
RISE-2425602,
OAC-2504860,
RISE-2614590,
and NASA grants
80NSSC24K0548,
80NSSC24K0843,
80NSSC24M0174,
80NSSC25K7708.
M.K.G. acknowledges support from NSF grants OAC-2504861 and OAC-2513887.
\end{acknowledgments}

\bibliographystyle{aasjournalv7}

\end{document}